\documentclass[fleqn,10pt,numrefs]{olplainarticle}
\usepackage{comment,xcolor}
\usepackage{lineno}
\usepackage{verbatim}
\usepackage{soul}  
\usepackage{setspace} 
\usepackage{xcolor}
\usepackage{graphicx}
\usepackage{subcaption} 
\usepackage{hyperref}
\usepackage{mathtools}
\usepackage{paralist}

\title{Environmental fluctuations can undermine  microbial cooperative resistance in chemostat models}

\author[1]{Shaurya Pratap Singh\thanks{\text{Corresponding author: bcfb6261@leeds.ac.uk}}}
\author[2,3,1]{Llu\'is Hern\'andez-Navarro}
\author[1]{Mauro Mobilia\thanks{\text{Corresponding author: M.Mobilia@leeds.ac.uk}}}
\affil[1]{Department of Applied Mathematics, School of Mathematics, University of Leeds, Leeds LS2 9JT, United Kingdom}
\affil[2]{Department of EMIT, School of EPSEM, Universitat Polit\`ecnica de Catalunya -- BarcelonaTech (UPC), Manresa 08242, Spain}
\affil[3]{Computational Biology and Complex Systems Group (BIOCOM-SC), Department of Physics, Universitat Polit\`ecnica de Catalunya -- BarcelonaTech (UPC),
08028 Barcelona, Spain}


\date{\today}

\begin{abstract}

Microbes often evolve in fluctuating environments, where toxin concentrations and resource abundance vary over time and are coupled to population dynamics. However, the effects of feedback loops between changing environmental conditions and microbial communities are poorly understood. Here, we study  a clonal population of $\beta$-lactamase-producing bacteria in chemostat settings where cells mount a cooperative defence by degrading a $\beta$-lactam antibiotic and resource availability varies. Nutrient fluctuations are represented by a time-varying carrying capacity randomly and endlessly switching between two values corresponding to abundant and scarce  resources.
For this prevalent form of cooperative resistance,  drug inactivation yields a race between population extinction and antibiotic degradation that is influenced by environmental variability (EV).
We analyse how  EV and demographic fluctuations jointly influence the population's fate.
In particular, we study how the rates of drug inflow/outflow, its initial concentration, and the  carrying capacity switching parameters affect the probability and mean time of population extinction. By comparing the results with those obtained for a constant carrying capacity, we show that EV significantly affects, and often enhances, the extinction probability of the enzyme producers because scarce-resource periods shrink populations and amplify random fluctuations, thereby helping undermine drug resistance.

\end{abstract}

\begin{document}

\flushbottom
\maketitle
\thispagestyle{empty}

\section{Introduction}
Microbial populations generally live in fluctuating environments where they evolve under volatile  conditions  changing endlessly. For instance, temperature, pH, toxin concentration and nutrient levels can all vary suddenly over extended periods
~\cite{hibbingBacterialCompetitionSurviving2010,ISME2016,nguyen2021,Murugan21}. These abiotic changes, encoding what is referred to as environmental variability (EV), often shape the eco-evolutionary dynamics of  microbial communities~\cite{Chesson94,smits2017,cignarella2018,Cremer2019,rodriguez-verdugoRateEnvironmentalFluctuations2019,abdul2021}.
In small populations, demographic fluctuations (DFs) are
another important source of randomness since they can lead to the extinction or fixation of a strain - respectively, when one type is lost or takes over the population~\cite{Ewens,Kimura,Review2018,Cremer2019,Murugan21,nguyen2021,Mobilia2026}.
The  changes of the size and makeup of biological populations  are generally interdependent, and 
EV and DFs are often coupled~\cite{Roughgarden,chuang2009,melbinger2010,cremer2011,cremer2012,sanchez2013,Cremer2019,Murugan21,Wienand2017,Wienand2018}. EV affects the population size which in turn modulates the amplitude of DFs, and hence influences the evolutionary dynamics~\cite{Wienand2017,Wienand2018,west2020,Taitelbaum2020,Shibasaki2021,Taitelbaum2023,Hernandez2023,Asker2023,Hernandez2024,Asker2025,Hernandez2026}.
This leads to population--environment feedback loops~\cite{sanchez2013,Yurtsev13,Wienand2017,Wienand2018,Taitelbaum2020,Wood2020,Murugan21}
that are particularly relevant for the dynamics of  antimicrobial resistance (AMR)~\cite{coatesAntibioticinducedPopulationFluctuations2018,mahrt2021bottleneck,nguyen2021,bottery2021ecology,Hernandez2023,Hernandez2024,Hernandez2026,raatzPromotingExtinctionMinimizing2023,fruetSpatialStructureFacilitates2024a}. This is notably the case when EV
gives rise to population bottlenecks, where small microbial colonies are prone to fluctuation-driven extinction~\cite{Wahl02,patwaAdaptationRatesLytic2010,Brockhurst2007b,Asker2025,Hernandez2026}.

The rise of AMR is a global threat~\cite{oneill2016tackling,naghavi2024global}, and it is of paramount importance to understand the mechanisms that can limit its spread. Many microbes produce enzymes that modify their local environment
and the enzymatic degradation of environmental toxins is a prevalent 
mechanism of microbial defence. Relevant examples include antibiotic-degrading enzymes such as \(\beta\)-lactamase~\cite{livermore95,bush2016beta,betalactam2019,vega2014collective} whose action in detoxifying the environment can be seen as a  form of cooperative behaviour where drug inactivation provides shared protection across the community~\cite{Yurtsev13,vega2014collective,Saebelfeld2022,verdon2024habitat}.
Enzymatic drug degradation has notably been studied in the framework of  public goods, addressing how enzyme production can be maintained with non-producers reaping the benefits without paying  the cost of enzyme
production~\cite{Yurtsev13,vega2014collective,lindsay2024,mizrahi2022,sichert2021}. The 
 inactivation of antimicrobials by  microbes producing resistance enzymes often lead to the persistence of drug-resistant cells in large populations and static environments~\cite{Yurtsev13,vega2014collective,meredith2015,bottery2016selective}.
 The picture is completely different in temporally fluctuating environments: Assuming that cooperative drug degradation is triggered when the number of 
resistant cells is above a certain threshold, it was shown that the joint effect of environmental and demographic fluctuations  can cause population bottlenecks
leading to the eradication of resistance in well-mixed and spatial settings~\cite{Hernandez2023,Hernandez2024,Hernandez2026}.

Here, we study the dynamics of a clonal population, consisting only  of resistance enzyme producers, in chemostat settings ~\cite{Chemostat-book,Yoshida2003,nguyen2021,abdul2021,Shibasaki2021,Lambert2014,Li2022} by focusing on population--environment feedback~\cite{sanchez2013,Yurtsev13,Wienand2017,Wienand2018,Taitelbaum2020,Murugan21}. Our theoretical models are inspired by the well-studied
example where antibiotic-resistant cells produce $\beta$-lactamase enzymes that degrade  $\beta$-lactam antibiotics\cite{livermore95,bush2016beta,betalactam2019,vega2014collective}. Consistent with the production of $\beta$-lactamase  being used as a cooperative defence mechanism against the antibiotic, enzyme-producing bacteria typically survive when the initial population size is high while it tends to die out when  their initial density is low (``inoculum effect'')~\cite{vega2014collective,Artemova2015,meredith2015,Saebelfeld2022,verdon2024habitat}. Theoretical modelling has shown that this effect can be envisioned  as a race for survival dependent on the  timescales for antibiotic killing versus antibiotic degradation~\cite{geyrhofer2023}. Recently, it has been shown that stochastic habitat fragmentation can dramatically increase the
survival probability of drug-resistant bacteria~\cite{verdon2024habitat}.
However, the joint effects of eco-evolutionary coupling and environmental variability have not yet been studied, in particular feedback loops between fluctuating  environmental conditions and the population are still poorly understood.

We consider coarse-grained time-fluctuating chemostat models with and without drug input, inspired by chemostat settings commonly used in controlled laboratory experiments
~\cite{Chemostat-book,Yoshida2003,nguyen2021,abdul2021,Shibasaki2021,Lambert2014,Li2022}. 
The changing abundance of nutrients is encoded in a time-switching carrying capacity~\cite{Wienand2017,Wienand2018,west2020,Taitelbaum2020,Shibasaki2021,Taitelbaum2023,Hernandez2023,Asker2023,Hernandez2024,Asker2025,Hernandez2026,Mobilia2026} and the drug is  continuously degraded by enzyme-producing bacteria. Here, we  study how  environmental and demographic fluctuations jointly affect the extinction of antibiotic-resistant cells. Our mathematical and computational approaches
particularly focus on the influence of population--environment feedback (change of drug concentration, switching of the carrying capacity) on the fate of the eco-evolutionary dynamics.
As main findings, we show that EV can significantly enhance the extinction probability of microbes that engage in collective defence through enzymatic drug degradation, and thereby help combat resistance to  $\beta$-lactam antibiotics.

In the next section, we introduce the class of coarse-grained time-fluctuating  models that we study and outline our methods.
In Sections \ref{Section:No-drug} and \ref{Section:Chemostat}, we present our results for the population extinction probability, first for the variant without inflow and outflow   of antibiotic (Sec.~\ref{Section:No-drug}), and then for the model with drug supply and removal (Sec.~\ref{Section:Chemostat}).
Section \ref{Sec:PhaseII} is dedicated to the analysis of the  population recovery dynamics. We discuss the biological significance of our findings and present our conclusions in Sec.~\ref{Section:Conclusion}.
Additional information and computational details are given in the electronic supplementary material (SM)~\cite{SM2026}.

\begin{figure*}
    \centering

    \begin{subfigure}[t]{0.49\linewidth}
        \raggedright
        \makebox[0pt][l]{\textnormal{(\textit{a})}}%
        \makebox[\linewidth][c]{
        }
        \par\vspace{1mm}
        \centering
        \includegraphics[width=\linewidth]{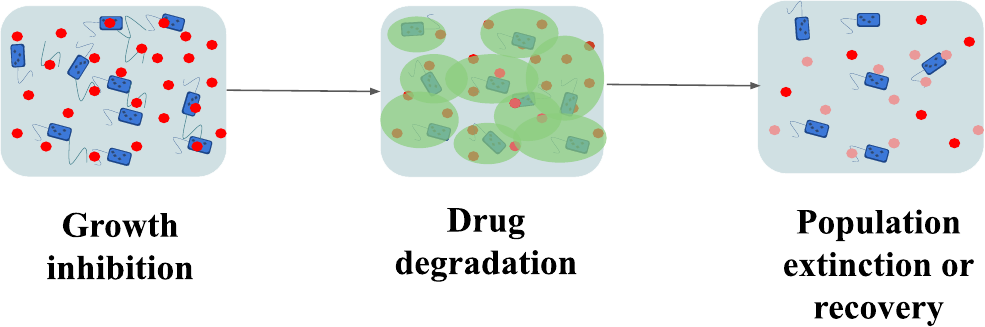}
        \label{fig:drug_inactivation}
    \end{subfigure}
    \hfill
    \vrule width 0.5pt
    \hfill
    \begin{subfigure}[t]{0.45\linewidth}
        \raggedright
        \makebox[0pt][l]{\textnormal{(\textit{b})}}%
        \makebox[\linewidth][c]{\textnormal{Environmental switching}}
        \par\vspace{1mm}
        \centering
        \includegraphics[width=\linewidth]{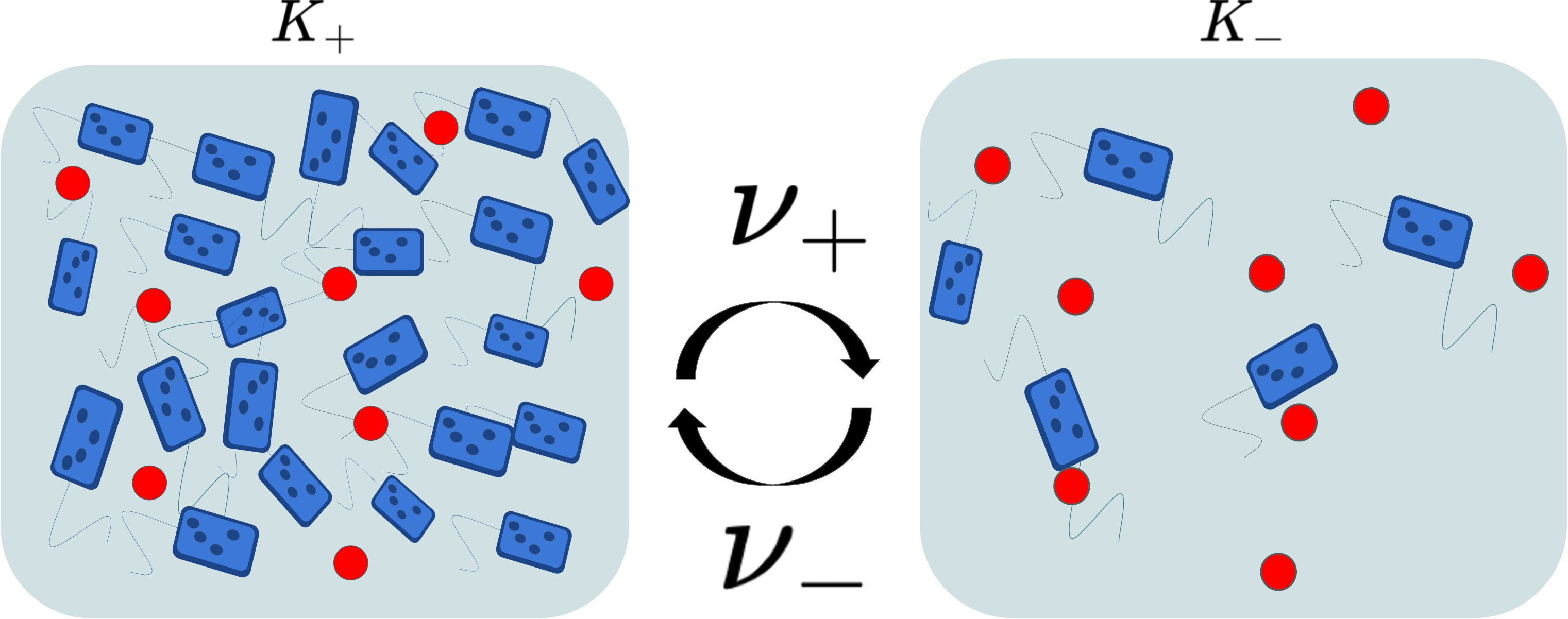}
        \label{fig:switching}
    \end{subfigure}

    \noindent\rule{\linewidth}{0.5pt}

    \begin{subfigure}[t]{1.0\linewidth}
        \raggedright
        \makebox[0pt][l]{\textnormal{(\textit{c})}}%
        \makebox[\linewidth][c]{\textnormal{Extinction trajectories}}
        \par\vspace{1mm}
        \centering
        \includegraphics[width=0.85\linewidth]{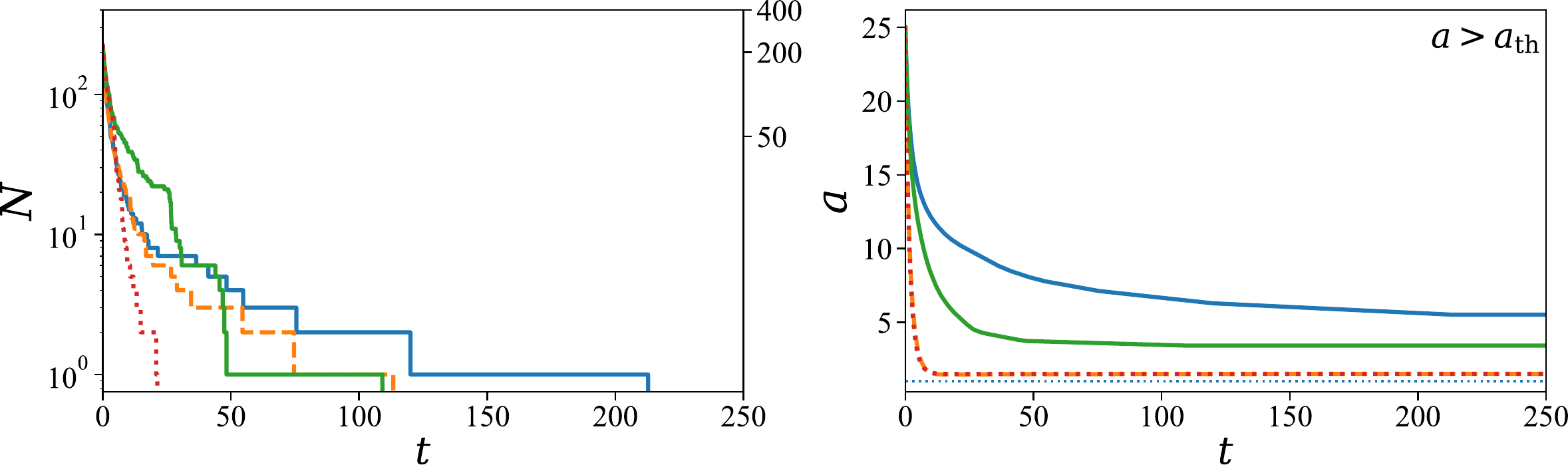}
        \label{fig:extinction_sample_trajectories}
    \end{subfigure}
    \begin{subfigure}[t]{1.0\linewidth}
        \raggedright
        \makebox[0pt][l]{\textnormal{(\textit{d})}}%
        \makebox[\linewidth][c]{\textnormal{Survival trajectories}}
        \par\vspace{1mm}
        \centering
        \includegraphics[width=0.85\linewidth]{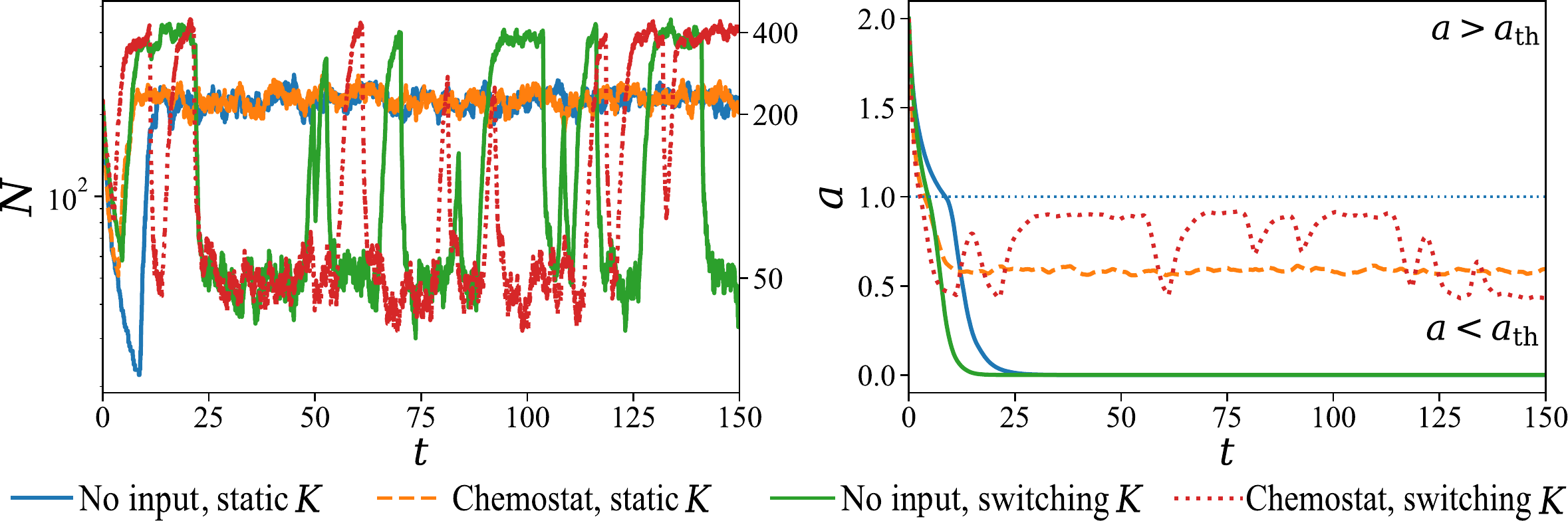}
        \label{fig:survival_sample_trajectories}
    \end{subfigure}
    \caption{ 
    (a)  Microbial growth inhibition and drug degradation. Left:
    For $a\geq a_{\rm th}$, the antibiotic (red dots) inhibits microbial growth (blue rectangles).
    Middle: Bacteria produce $\beta$-lactamase enzymes degrading the antibiotic (green shadow).
    In the chemostat model, there is a continuous inflow/outflow of drug at respective rates $b_{\rm in}$ and $b_{\rm out}$, with $b_{\rm in}=b_{\rm out}=0$ in a variant without any drug supply /removal; see Sec.~\ref{Section:Model-Methods}.
    Right:  Starting from $a_0>a_{\text{th}}$ and $N_0$ microbes, $N$ and $a$ first decrease and, depending on the value of $N$  when $a$ approaches $a_{\text{th}}$, the population either goes extinct or recovers.
    (b)     The  population is subject to a  carrying capacity $K(t)$, encoding time-varying resource limitations (see Fig.~S1 in \cite{SM2026}), that switches between $K=K_-$ (scarce resources)  and $K=K_+$ (nutrient rich) at rates $\nu_{\pm}$.
    (c,d) Sample paths of extinction and survival dynamics. Dashed  lines correspond to the chemostat model ($b_{\rm{in}},b_{\rm{out}}>0$) and solid lines to the case $b_{\rm in}=b_{\rm out}=0$. The case with a constant carrying capacity $K=\bar{K}$ is shown in blue and orange, and the sample paths with  $K$ switching at rate $\nu_{\pm}=0.1 $ are in green and red;  dotted  horizontal  blue lines (right)  show $a_{\text{th}}=1.0$.
    (c) Extinction dynamics: If $N$ does not remain large enough while  $a\geq a_{\text{th}}$, $N\to 0$ (population extinction, left) and the drug remains active ($a\geq a_{\text{th}}$ , right).     Left: Sample paths of $N(t)$ towards extinction in semi-log scale (for visualization, the lowest value of the vertical axis is $0.75$.) 
    Right:
    Sample trajectories of $a(t)$ approaching  stationarity at $a\geq a_{\text{th}}$. Here, $b_{\rm{in}}=0.6, b_{\rm{out}}=0.4$ and $a_0=25$.
    (d)   If $N$ is large enough  when  $a< a_{\text{th}}$, the population recovers.
    Left: Sample paths of $N(t)$   (semi-log scale). $N(t)$ grows and then   $N\approx \bar{K}$ when $K=\bar{K}$ is constant, while $N$
    fluctuates  in turn about $K_-$ and $K_+$ when $K$ switches at rate $\nu_{\pm}=0.1$. Right: Sample trajectories of $a(t)$, with  $a_0=2$. When $b_{\rm{in}}= b_{\rm{out}}=0$ , $a$ vanishes (blue and green). In the chemostat model, here with $b_{\rm{in}}=0.42, b_{\rm{out}}=0.4$, $a$ approaches a stationary value  $a< a_{\text{th}}$
    when $K=\bar{K}$  (orange) and keeps fluctuating under time-switching
    $K$ (red).
    Other parameters in (c) and (d): $\alpha=0.0014$, $K_+=400$,  $K_-=50$, $\bar{K}=N_0=225$.  }
    \label{fig:Fig1}
\end{figure*}

\section{Models \& Methods}
\label{Section:Model-Methods}
\subsection{Dynamics of cooperative resistance \& enzymatic degradation in chemostat models }
\label{Section:Model1}

We consider a well-mixed microbial population of  fluctuating size that at time $t$ consists of $N(t)$ bacteria producing $\beta$-lactamase enzymes. Starting from an initial  clonal population of $N_0$ microbes ($N_0= N(0)$ is the inoculum size), the bacteria degrade a $\beta$-lactam antibiotic to which they are exposed
~\cite{livermore95,bush2016beta,betalactam2019,vega2014collective,lindsay2024,mizrahi2022,sichert2021,Saebelfeld2022,geyrhofer2023,verdon2024habitat}. In our coarse-grained modelling approach, inspired by chemostat settings~\cite{Chemostat-book,nguyen2021,abdul2021,Shibasaki2021,Lambert2014,Li2022}, the population, subject to a carrying capacity $K$, grows logistically when the antibiotic concentration $a(t)$ is below a drug-inactivation threshold $a_{\text{th}}$ ($a<a_{\text{th}}$), while it dies at per capita rate  $N/K$ when $a\geq a_{\text{th}}$; see Fig.~\ref{fig:Fig1} (a).  The antibiotic concentration is continuously degraded by
 $\beta$-lactamase-producing microbes and decreases over time. When
   $a<a_{\text{th}}$,  this  results in the  inactivation of the antibiotic across the population (cooperative resistance); see Fig.~\ref{fig:Fig1}(a). $a_{\text{th}}$ can therefore be interpreted as the single cell minimum inhibitory concentration (scMIC)~\cite{andersson2011,vega2014collective,Artemova2015,geyrhofer2023,verdon2024habitat}. When $a\geq a_{\text{th}}$, the antibiotic is active and cause the extinction of the microbial population; see Fig.~\ref{fig:Fig1}(c).

To account for DF, the population dynamics is formulated at an individual-based level as birth-death process~\cite{allenIntroductionStochasticProcesses2010b,Ewens} 
defined by the birth (or division) and death of a single $\beta$-lactamase producer~\cite{Wienand2017,Wienand2018,west2020,Taitelbaum2020,Shibasaki2021,Taitelbaum2023}:
\begin{align}
    N\stackrel{T_N^+}{\longrightarrow} N+1  \text{ (birth/division)} \quad\text{and} \quad N\stackrel{T_N^-}{\longrightarrow} N-1 \text{ (death)},
\label{eq:BD}
\end{align}
with transition rates
\begin{equation}
\label{eq:Transition_rates}
        T_N^+= \gamma~\Theta\left(a_{\text{th}}-a\right)N =
        \begin{cases}
         0 & \text{if }  a\geq a_{\text{th}}\\
         \gamma{N} &\text{if } a <a_{\text{th}},
        \end{cases}
        \quad \text{and}\quad
        T_N^- = \frac{\gamma}{K}N^2,
\end{equation} %
where $\Theta(x)$ is the Heaviside function (such that $\Theta(x)=1$ if $x> 0$
and $\Theta(x)=0$ otherwise). The rate $\gamma$ controls the logistic growth of the population (see Sec.~\ref{Section:MF}), and can be fixed by setting the unit of time. Henceforth,  $\gamma =1$ without loss of generality. The carrying capacity $K$ can be derived from  nutrient dynamics in the chemostat theory framework~\cite{Chemostat-book} and provides a coarse-grained measure of environmental resource limitations; see Sec.~A 
 in the SM \cite{SM2026}.  The per-capita death rate $N/K$ is large  when nutrients are scarce and is small when resources are abundant~\cite{Wienand2017,Wienand2018,west2020,Taitelbaum2020,Shibasaki2021,Taitelbaum2023,Hernandez2023,Asker2023,Hernandez2024,Asker2025,Hernandez2026,Mobilia2026,cremer2011}.

In the chemostat setting, a $\beta$-lactam antibiotic continuously flows in and out at respective rates $b_{\text{in}}$ and $b_{\text{out}}$ (assumed to be of order one, likewise $a_{\text{th}}$). Starting from an initial concentration  $a_0\equiv a(0)>a_{\text{th}}$ of antibiotic,
$\beta$-lactam   is degraded by $\beta$-lactamase-producing bacteria at a
rate $\alpha N$ proportional to $N$, where $\alpha$ is assumed to be a positive constant parameter; see Sec.~B 
of \cite{SM2026}. In the same spirit as in Refs.~\cite{geyrhofer2023,verdon2024habitat}, the change in the  drug concentration
is thus represented by the mass balance equation~\cite{Chemostat-book}
\begin{equation}
\label{eq:ABeq-chem}
\dot{a}(t)=b_{\rm in}-b_{\rm out}a(t)-\alpha N(t)a(t),
\end{equation}
where $\dot{a}(t)=da(t)/dt$ denotes the time derivative, and $\alpha>0$; see  Fig.~S1(a) and Sec.~B 
in \cite{SM2026}. We denote the drug supply-to-removal ratio
by $R\equiv b_{\rm in}/b_{\rm out}$, always assuming $R\leq a_0$. It is also relevant to consider a simpler variant  model without drug  inflow/outflow  ($b_{\text{in}}=b_{\text{out}}=0$)~\cite{geyrhofer2023,verdon2024habitat}, and drug degradation at rate $\alpha N$, yielding (see  Fig.~S1(b) and Sec.~A 
in \cite{SM2026})
\begin{equation}
\label{eq:ABeq-noinput}
\dot{a}(t)=-\alpha N(t)a(t).
\end{equation} 
In this work, we always assume an initial drug concentration above the inactivation threshold, i.e. $a_0>a_{\text{th}}$. The drug degradation rate $\alpha N$  can represent either extracellular or intracellular antibiotic inactivation; see Sec.~\ref{Section:Conclusion}. For the sake of mathematical tractability,   $\alpha$ is assumed to be independent of $a$. In Ref.~\cite{verdon2024habitat}, the drug inactivation process is assumed to satisfy Michaelis-Menten kinetics with a degradation rate that   is a nonlinear function of $a(t)$.  In  Sec.~B 
of \cite{SM2026}, we compare the predictions of this model with Michaelis-Menten kinetics for $a(t)$, and, for the biologically realistic parameters considered here, obtain similar results; see Figs.~S2 and S3 in \cite{SM2026}.
Notice that, while Eqs.~\eqref{eq:ABeq-chem} and \eqref{eq:ABeq-noinput} look like
ordinary differential equations,  $\alpha N$ is stochastically modulated
by the population.
Hence,  when  $\{N(t)\}$ is the  birth-death process with  transition rates \eqref{eq:Transition_rates},
$a(t)$ is  a piecewise-deterministic Markov process~\cite{davisPiecewiseDeterministicMarkovProcesses1984,Rudnicki2015} coupled to $N$: between successive birth/death events, $N$ remains fixed and $a(t)$ evolves deterministically according to Eqs.~\eqref{eq:ABeq-chem} and \eqref{eq:ABeq-noinput}. The rate of drug degradation thus varies after $N$ changes by one unit; see   Sec.~C 
in \cite{SM2026}.
The dynamics is characterised by  population--environment feedback: microbes detoxify the environment (drug degradation)
according to  Eqs.~\eqref{eq:ABeq-chem} and \eqref{eq:ABeq-noinput} while the antibiotic inhibits their growth when $a\geq a_{\text{th}}$.  Henceforth, the process in which
 $N$ is coupled to Eq.~\eqref{eq:ABeq-chem} is called the ``chemostat model'',  while the ``without-drug-input model'' refers to
 the case with $b_{\text{in}}=b_{\text{out}}=0$.

Individual-based models of cooperative resistance have been studied in Refs.~\cite{Hernandez2023,Hernandez2024,Hernandez2026} by 
assuming that cooperation was triggered when the number or concentration of $\beta$-lactamase producers exceeded a critical number, assuming that drug degradation occurs on a faster timescale than the evolutionary dynamics~\cite{Yurtsev13,vega2014collective}.
Here, more generally,  with Eqs.~\eqref{eq:Transition_rates}-\eqref{eq:ABeq-noinput}, we track how $a(t)$ changes continuously with the population  and affects its dynamics.
The effect of stochastic habitat fragmentation was studied in Ref.~\cite{verdon2024habitat} for a model without carrying capacity.

\subsection{Time-switching carrying capacity}
\label{Sec:Model-switching}
In addition to drug supply/removal, chemostat systems are also characterised by nutrient inflow and outflow; see Fig.~S1
in Sec.~A 
of \cite{SM2026}.
Classically, the limitations on the population growth by available resources is represented
by a carrying capacity $K$~\cite{Chemostat-book,Roughgarden,Smith2015} (Sec.~A 
of \cite{SM2026}).
Microbes often evolve in time-varying 
environments where they are subject to sudden changes of  resource availability~\cite{wittingMicrofluidicSystemCultivation2024,Shibasaki2021,rodriguez-verdugoRateEnvironmentalFluctuations2019,coatesAntibioticinducedPopulationFluctuations2018,hengge-aronis_survival_1993,morleyEffectsFreezethawStress1983,vasi_long-term_1994}, and can experience alternating periods of harsh and mild environmental conditions ~\cite{wahlEvaluatingImpactPopulation2002,fux_survival_2005,Brockhurst2007a,acar_stochastic_2008,proft2009microbial,caporaso_moving_2011,himeoka_dynamics_2020,Tu20}. These are often described by binary-state models~\cite{thattai2004,kussell2005,acar_stochastic_2008,abdul2021}. A simple  way to represent this form of EV  consists of letting the carrying capacity to randomly switch between two values~\cite{Wienand2017,Wienand2018,west2020,Taitelbaum2020,Shibasaki2021,Hernandez2023,Asker2023,Hernandez2024,Asker2025,Hernandez2026}.
Here, we consider binary
time-varying carrying capacity $K(t)\in \{K_-,K_+\}$, where $K_+>K_-$; see Sec.~A
of \cite{SM2026}, with
$K=K_+$ when resources are abundant (mild conditions) and $K=K_-$ when nutrients are scarce  (harsh conditions) ~\cite{Wienand2017,Wienand2018,west2020,Taitelbaum2020,Shibasaki2021,Taitelbaum2023,Hernandez2023,Asker2023,Hernandez2024,Asker2025,Hernandez2026}; see Fig.~\ref{fig:Fig1}(b) and Fig. S1 of \cite{SM2026}. We thus define the time-switching carrying capacity as
\begin{equation}
    \label{eq:K(t)}
    K(t)=\frac{1}{2}\left[K_++K_- +\xi(t)(K_+-K_-)\right],
\end{equation}
where $\xi(t)\in\{-1,1\}$ is a coloured dichotomous  Markov noise (DMN)~\cite{Bena2006,HL06,Ridolfi11}. The DMN
switches between $\pm 1$ according to $\xi \to -\xi$ at rate $\nu_{\pm}$ when $\xi=\pm 1$~\cite{Bena2006,HL06,Ridolfi11}. As in Refs.~\cite{Wienand2017,Wienand2018,west2020,Taitelbaum2020,Shibasaki2021,Taitelbaum2023,Hernandez2023,Asker2023,Hernandez2024,Asker2025,Hernandez2026,Mobilia2026}, it is convenient to write $\nu_{\pm}=\nu(1\mp \delta)$, where   $\nu\equiv (\nu_{-}+\nu_{+})/2$ 
and
\(\delta\equiv (\nu_{-}-\nu_{+})/(2\nu)\) are respectively the mean switching rate and the switching bias (when $\delta>0$ switching is biased towards mild conditions).
When the DMN is at stationarity, all instantaneous correlations become time-independent and $\xi=\pm 1$ with a probability $(1\pm \delta)/2$. Hence, $\langle \xi (t)\rangle=\delta$, where $\langle \cdot \rangle$ denotes the ensemble average, and  $1/(2 \nu)$ is the finite DMN  correlation time~\cite{Bena2006,HL06,Ridolfi11,Taitelbaum2020,Taitelbaum2023}. 
According to Eq.~\eqref{eq:K(t)}, $K(t)$ switches back and forth at rates $\nu_\pm$:
$K_+\xrightleftharpoons[\nu_-]{\nu_+}K_-$; see  Fig.~\ref{fig:Fig1}(b). In this work, $K(t)$ is at stationarity which means
that it is initialised with $K(0)=K_{\pm}$ with probability $(1\pm \delta)/2$, yielding the average
 $\langle K \rangle=\frac{1}{2}\left[(1-\delta)K_- + (1+\delta)K_+\right]$~\cite{Bena2006,HL06,Ridolfi11,Taitelbaum2020,Taitelbaum2023,Wienand2017,Wienand2018,west2020,Asker2025,Hernandez2026,Mobilia2026,Shibasaki2021}.

For constant resources, the carrying capacity remains constant and is  denoted by $K=\bar{K}$, and the population death rate is $T^-_N=N^2/\bar{K}$. For fluctuating resources, $K$ is given by Eq.~\eqref{eq:K(t)} and the population death rate  is $T^-_N=N^2/K_{\pm}$ when $\xi=\pm 1$. The dynamics of $N$, $a$ and $K$ are thus interdependent and $\{N(t),a(t), K(t)\}$ is
a multivariate Markov process with coupled discrete and continuous components. Its simulation thus requires  the event-driven  method  described in Sec.~C 
of \cite{SM2026}.
The limits of slow and fast switching of $K(t)$ are particularly relevant for our discussion. When $\nu\ll 1$ (slow switching), we consider that there are no switches of $K$ over  long periods of duration  $\sim 1/\nu\gg 1$. When 
$K$ switches very  frequently ($\nu\gg 1$, fast switching),
the environmental noise self-averages and the population death rate is approximated by $T^-_N\approx N^2/{\mathcal K}
\equiv 
N^2\langle \frac{1}{K(t)}\rangle$, where $1/K(t)$ is replaced by its average 
$\frac{1}{{\mathcal K}}\equiv\langle \frac{1}{K(t)}\rangle =\frac{1+ \delta}{2K_+}+\frac{1- \delta}{2K_-}$~\cite{HL06,Ridolfi11,Wienand2017,Wienand2018}.
We thus have~\cite{Wienand2017,Wienand2018,west2020,Taitelbaum2020,Asker2025,Hernandez2026,Mobilia2026}:
\begin{equation}
 \label{eq:Klim}
 K(t)\approx
 \begin{cases}
         K(0)=K_{\pm} \;\;\text{with probability }  \frac{1\pm \delta}{2} & \text{ for $t\ll 1/\nu$ when } \nu \ll 1,\\
         {\mathcal K}=\frac{2K_+K_-}{(1-\delta)K_+ + (1+\delta)K_-}&\text{when } \nu \gg 1.
        \end{cases}
\end{equation}

 \subsection{Two phases: growth inhibition \& recovery}
\label{Section:MF}
  
The dynamics of $\{N(t), a(t), K(t)\}$ are characterised by different forms of population--environment feedback. On the one hand, a large drug concentration leads to a decrease of the microbial population, whose death rate is enhanced by a small carrying capacity. As $N$ decreases, the antibiotic inactivation is less effective, leading to a continued decay of $N$ until extinction can occur. On the other hand, a large population causes the effective degradation of the antibiotic and the decline of its concentration. When $a$ drops below $a_{\rm th}$, this can lead to  the recovery of the population.
  We thus distinguish two phases:
  \begin{compactitem}
   \item  {\it Phase I (microbial growth inhibition):} In Phase I, $a\geq a_{\rm th}$, the drug is active and entirely suppresses the population growth; see Eq.~\eqref{eq:Transition_rates}. This results  in a decline of $N$ while the drug is continuously degraded over time; see Eqs.~\eqref{eq:ABeq-chem} and \eqref{eq:ABeq-noinput}. Phase I dynamics is thus characterised by a race between $N$ and $a$. If $N=0$ while $a\geq a_{\rm th}$, the population goes extinct.
   \item {\it Phase II (population recovery):}
   If the race of Phase I ends with $a$ reaching $a_{\rm th}$ while $N>0$, the population can survive Phase I and reaches Phase II where growth is reactivated and
   it recovers. The population is generally maintained in Phase II. However, EV and DFs can  lead to the extinction of a population that has reached Phase II; see Sec.~\ref{Sec:ExtChem}.
  \end{compactitem}

\section{Extinction in Phase I of the without-drug-input model}
\label{Section:No-drug}
For simplicity, we first study the Phase I of the   without-drug-input model ($b_{\rm in}=b_{\rm out}=0)$) defined by Eqs.~\eqref{eq:Transition_rates} and \eqref{eq:ABeq-noinput}; see Fig.~\ref{fig:Fig1}(c,d). A central quantity for our discussion is the (overall) population extinction probability  defined as $P_{\text{ext}}\equiv \mathbb{P}\left(t_\text{ext}<\infty\right)$, where  $t_\text{ext}\equiv {\rm inf}\left\{t\geq 0: N(t)=0\right\}$ is the extinction time ($\mathbb{P}\left(\cdot\right)$ denotes the probability that the condition $(\cdot)$ is satisfied). In principle, extinction can occur in both Phases I and II with respective probabilities $P_{\text{ext}}^{I}\equiv \mathbb{P}\left(t_\text{ext}|a(t_\text{ext})\geq a_{\text{th}}\right)$ and $P_{\text{ext}}^{II}$. However, when $N_0\gg 1$ and $K\gg 1$, extinction is only observable in Phase I~\cite{assaf2017,AM10,AM11}, and for our purposes $P_{\text{ext}}\approx P_{\text{ext}}^{I}$. For our analytical treatment
(Sec.~D 
of \cite{SM2026}), we compute $ P_{\text{ext}}^{I}$.
The probability that the population survives Phase I is $P_{\text{surv}}^{I}= 1-P_{\text{ext}}^{I}$.
In our simulations, we sample $10^4$ replicas that we run for up to a set time $t_{M}=2500$
and
record {\it all extinction events} across both phases   (Sec.~C 
of \cite{SM2026}),  always finding $ P_{\text{ext}}\approx
 P_{\text{ext}}^{I}$. 
After the extinction at $t=t_{\text{ext}}$, drug concentration remains at
$a(t>t_{\text{ext}})=a(t=t_{\text{ext}})$; see Fig.~\ref{fig:Fig1}(c).
Below, for notational simplicity, $P_{\text{ext}}$
refers to either the overall extinction probability (simulations) or $P_{\text{ext}}^{I}$ (analytical predictions).

In addition to studying the properties of $P_{\text{ext}}$, the mean time for extinction in Phase I is analysed in Sec.~E 
of \cite{SM2026}.
\subsection{Mean-field analysis of the  without-drug-input model}
\label{Sec:MF_without-drug-input}
 As a reference, it is instructive to start by ignoring all fluctuations and consider the mean-field dynamics of $N$ and $a$
 in the Phase I ($a\geq a_{\text{th}}$), when the population is subject to a constant carrying capacity $K=\bar{K}\gg 1$.
 Without fluctuations, Eq.~\eqref{eq:ABeq-noinput}  is  interpreted as an ordinary differential equation
 and
 the Phase I dynamics of the  without-drug-input model is  defined  by the coupled   equations
\begin{equation}
 \label{eq:MF-N-PhaseI-nodrug}
\dot{N}(t)=T_N^+ -T_N^-=
         -\frac{N^2(t)}{\bar{K}} \quad \text{and} \quad
         \dot{a}(t)=
         -\alpha N(t)a(t), \quad \text{with} \quad a(t)\geq a_{\text{th}}  
\end{equation}
and  initial conditions $a(0)=a_0>a_{\text{th}}$,  $N(0)=N_0>0$.
Solving Eq.~\eqref{eq:MF-N-PhaseI-nodrug} gives
\begin{equation}
 \label{eq:MFsol-N-PhaseI-nodrug}
  N(t)=\frac{N_0}{1+\frac{N_0t}{\bar{K}}} \quad \text{ and } \quad
  a(t)=a_0\left[1+\frac{N_0 t}{\bar{K}}\right]^{-\alpha \bar{K}} \quad \text{ as long as $a\geq a_{\text{th}}$},
\end{equation}
with $N(t)\sim t^{-1}$ and $a(t)\sim t^{-\alpha \bar{K}}$  (for $t\geq t^*$, see  below).
Introducing the parameter 
$r\equiv(a_\text{th}/a_0)^{1/(\alpha \bar{K})}$ (with $0<r<1$), solving
$a(t^*)=a_{\text{th}}$ gives
the time $t^*=(\bar{K}/N_0)\left[r^{-1}-1\right]$ at which $a$ reaches $a_{\text{th}}$ in the realm of this mean-field description.
At mean-field level,  $a$ eventually drops below $a_{\text{th}}$ and reaches Phase II after a time $t^*$, with $t^*\gg 1$ if $r\ll 1$ and $t^*={\cal O}(\bar{K}/N_0)$ if $r\lesssim 1$.

These mean-field results ignore entirely fluctuations with which the population is not guaranteed to reach
Phase II and $t^*$ is randomly distributed; see below.

\begin{figure}[t!]
    \centering
    \begin{subfigure}{0.49\linewidth}
        \raggedright
        \textnormal{(\textit{a})}
        \par\vspace{1mm}
        \centering
        \includegraphics[width=\linewidth]{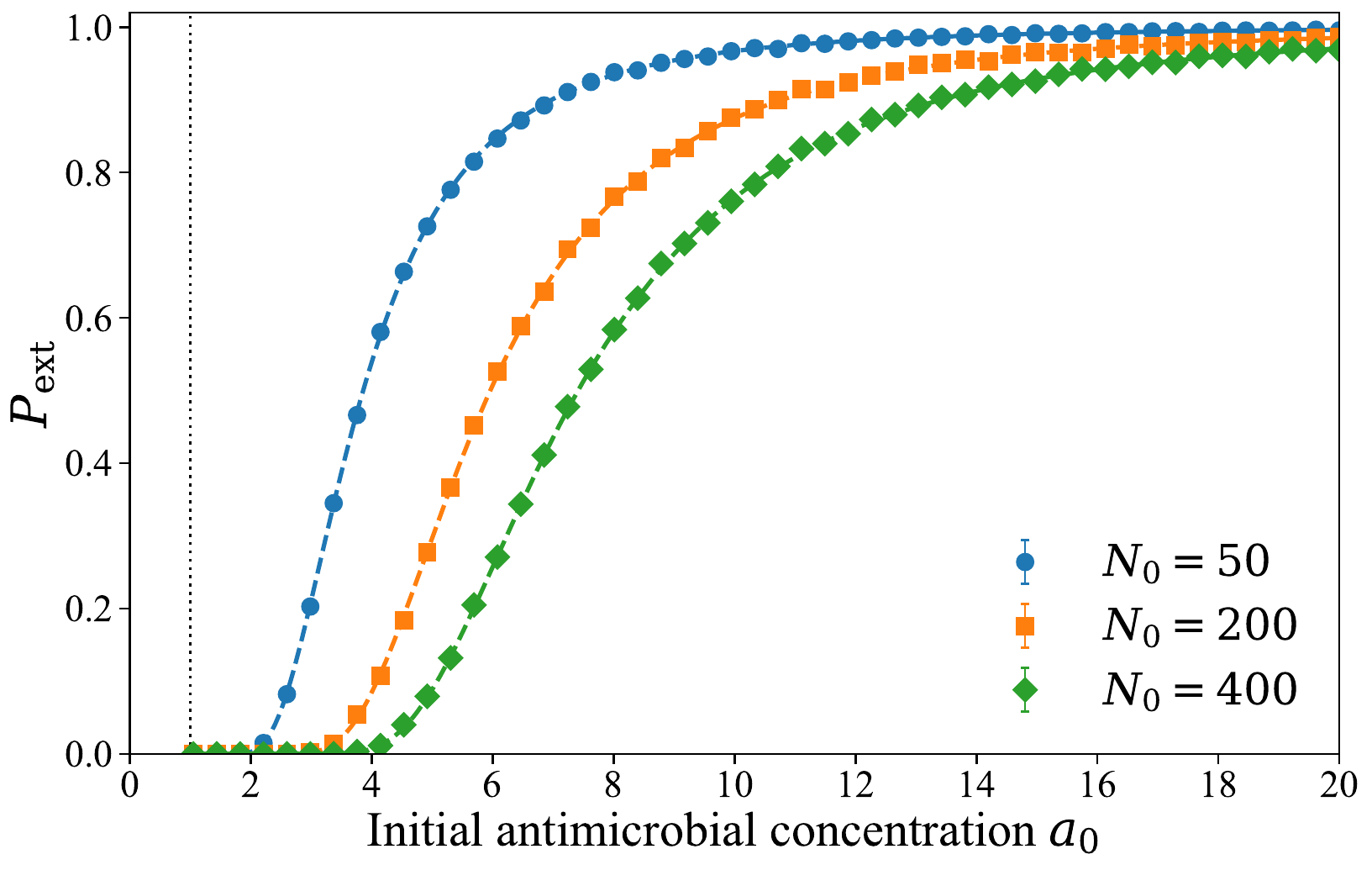}
        \label{fig:ext_alpha}
    \end{subfigure}
    \hfill
    \begin{subfigure}{0.49\linewidth}
        \raggedright
        \textnormal{(\textit{b})}
        \par\vspace{1mm}
        \centering
        \includegraphics[width=\linewidth]{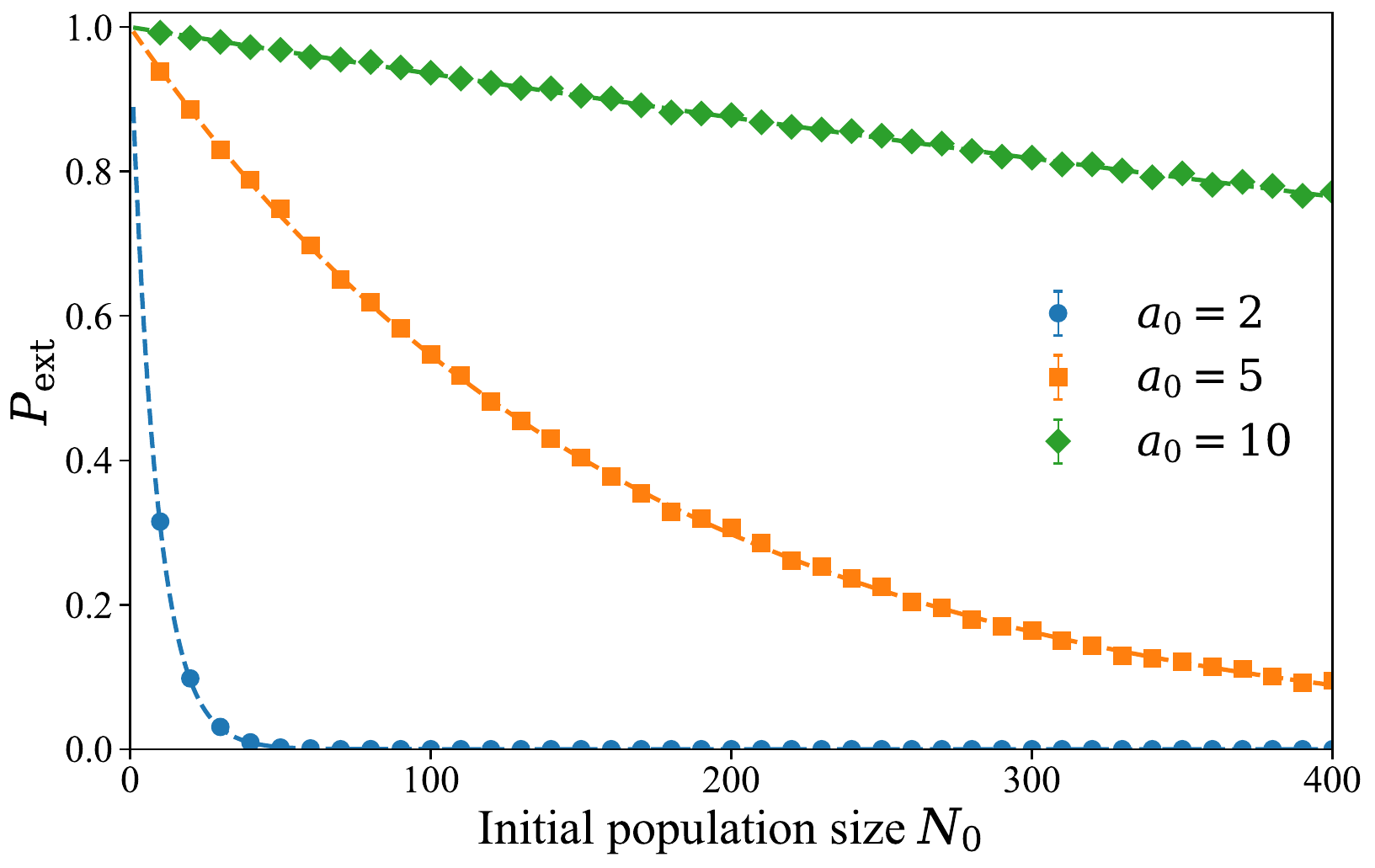}
        \label{fig:ext_N0}
    \end{subfigure}
   \caption{$P_{\text{ext}}$ in the without-drug-input model subject $K=\bar{K}$. Symbols are from stochastic simulations (see Sec.~C 
    of \cite{SM2026}) and lines are predictions of Eq.~\eqref{eq:Pext_no-drug}.
    (a) $P_{\text{ext}}$ vs $a_0$ for different  inoculum sizes: $N_0=50$ (circles, blue), $N_0=200$ (squares, orange), $N_0=400$ (diamonds, green).  (b) $P_{\text{ext}}$ versus  $N_0$ for different $a_0$: $a_0=2$ (circles, blue), $a_0=5$ (squares, orange), $a_0=10$ (diamonds, green).
    Parameters are: $\alpha=0.0014$, $a_{\mathrm{th}}=1$, and $\bar{K}=225$.
   Error bars are almost unnoticeable. 
   }
    \label{fig:Fig2}
\end{figure}
\subsection{Extinction-survival transition in the without-drug-input model}
\label{Sec:Extinction_ without-drug-input}
\begin{figure}[t]
    \centering
    \begin{subfigure}[t]{0.49\linewidth}
        \raggedright
        \textnormal{(\textit{a})}
        \par\vspace{1mm}
        \centering
        \includegraphics[width=\linewidth]{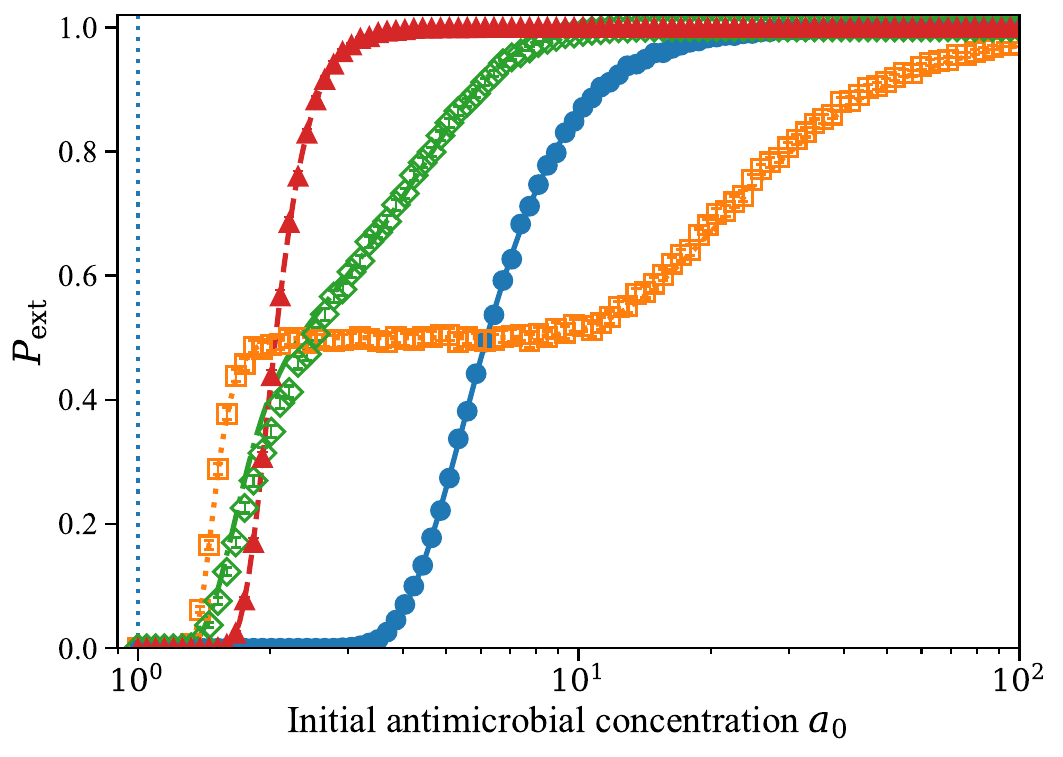}
        \label{fig:Pext_vs_ao_no-druga}
    \end{subfigure}
    \begin{subfigure}[t]{0.49\linewidth}
        \raggedright
        \textnormal{(\textit{b})}
        \par\vspace{1mm}
        \centering
        \includegraphics[width=\linewidth]{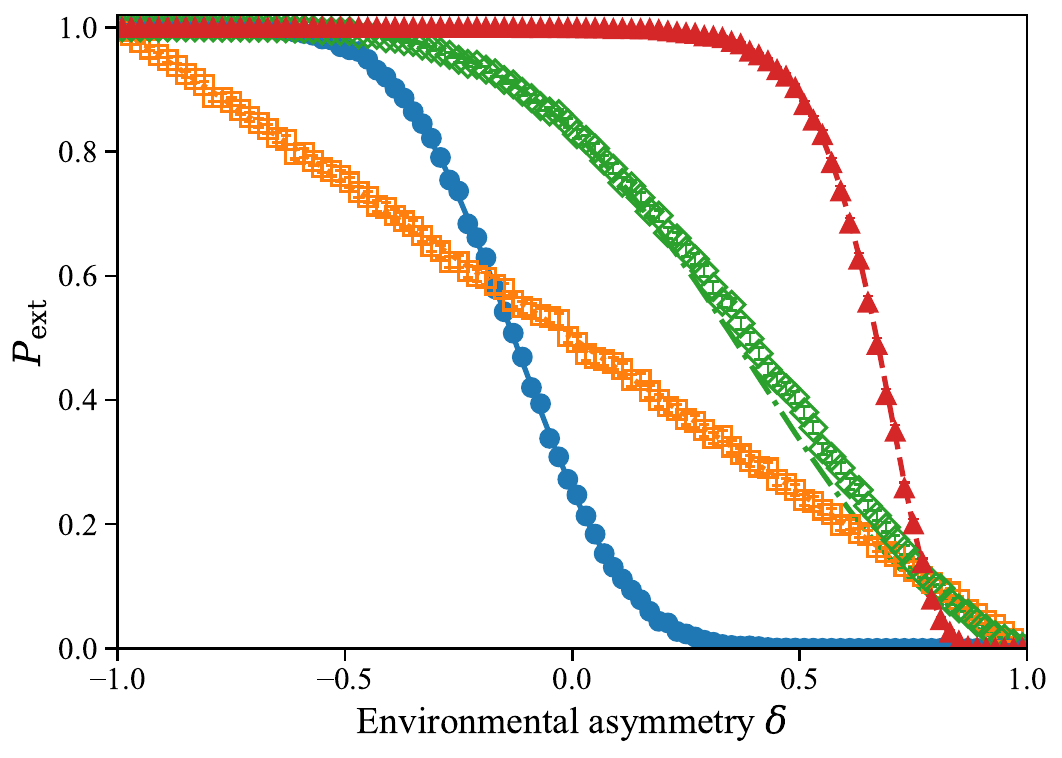}
        \label{fig:Pext_vs_ao_no-drugb}
    \end{subfigure}
    \caption{ 
   $P_{\text{ext}}$ in the without-drug-input model subject to $K(t)$ defined by Eq.~\eqref{eq:K(t)}. Symbols are from stochastic simulations (see Sec.~C 
    of \cite{SM2026}) and lines are predictions of Eq.~\eqref{eq:Pext_no-drug}, and from Eqs.~(S15), (S16), and (S19)  of \cite{SM2026}. Here, $N_0=\langle K\rangle=$ $\frac{1}{2}[K_++K_-+\delta(K_+ -K_-)]$; see Eq.~\eqref{eq:N0}.
    The switching rates are $\nu=100$ (triangles, red dashed line), $\nu=10^{-4}$ (squares, orange dotted line), $\nu=0.1$ (diamonds,  green dash-dotted line).
    For reference, we also show $P_{\text{ext}}$ for a constant carrying capacity $\bar{K}=\langle K \rangle=N_0$
     (circles, solid blue line).
    (a) $P_{\text{ext}}$ versus  $a_0$ in semi-log scale
    for different   $\nu$. The dotted vertical line shows $a_0=a_{\text{th}}=1$.
    (b) $P_{\text{ext}}$ versus  $\delta$ for different $\nu$ while $a_0=5$ is kept fixed.
    Other parameters  are $\alpha=1.4\cdot 10^{-3}$, $K_-=50$, $K_+=400$, and $a_{\text{th}}=1$. Error bars are almost unnoticeable (see Sec.~C 
    in \cite{SM2026}).}
    \label{fig:Pext_vs_ao_no-drug}
\end{figure}

When  $a_0>a_{\text{th}}$ and $b_{\rm in}=b_{\rm out}=0$,
$N(t)$ and $a(t)$ perform a downwards race
at the end of which the population can either survive or go extinct. In this section, we show that the probability of extinction or survival 
is greatly influenced by $K$,  $a_0$, and $N_0$.  
\paragraph{Extinction under constant carrying capacity.}
We first consider that the microbial population of initial size $N_0$ is subject to constant carrying capacity $K=\bar{K}\gg 1$. The solution of the PDMP Eq.~\eqref{eq:ABeq-noinput} is the sum $S_{N_0}$ of $N_0$ exponentially distributed random variables which follows a hypoexponential distribution; see Eq.~(S10) in 
Sec.~D.2 
of \cite{SM2026}. The  probability
that $a(t)$ remains above $a_{\text{th}}$ while $N\to0$ is thus
$\mathbb{P}\left(S_{N_0}\leq \frac{1}{\alpha}\ln{(a_0/a_{\text{th}})}\right)$
giving $P_{\text{ext}}$ in Phase I (see Eqs. (S13) and (S14) in  \cite{SM2026}):
\begin{equation}
\label{eq:Pext_no-drug}
P_{\text{ext}}(a_0,N_0,\bar{K})= (1-r(a_0,\bar{K}))^{N_0}, \quad \text{where } r(a_0,\bar{K}) \equiv \left( \frac{a_{\text{th}}}{a_0} \right)^{1/(\alpha \bar{K})}
\end{equation}
is the parameter measuring the competition between population decline and antimicrobial degradation  ($0<r<1$). $P_{\text{ext}}(a_0,N_0,\bar{K})$ gives $P_{\text{ext}}^{\rm I}$, and  only neglects the extinction events occurring  in Phase II (see Sec.~\ref{Sec:PhaseII}). Equation~\eqref{eq:Pext_no-drug} accurately reproduces $P_{\text{ext}}$ from simulations counting all extinction events (Figs.~\ref{fig:Fig2} and \ref{fig:Pext_vs_ao_no-drug}). In Fig.~\ref{fig:Fig2}(a), $P_{\text{ext}}=0$ when $a_0<a_{\text{th}}$ (inactive drug) and increases towards 1 as $a_0$ increases ($r\ll1$), this happens more rapidly for smaller $N_0$. Fig.~\ref{fig:Fig2}(b) confirms that $P_{\text{ext}}=(1-r)^{N_0}$ decreases with $N_0$, more slowly for higher $a_0$. Hence, survival is favoured by large $N_0$ (inoculum effect) and small $a_0$.

The expression of Eq.~\eqref{eq:Pext_no-drug} allows us to analyse in  detail the dependence of $P_{\text{ext}}$ on  $a_0$ and  $N_0$.  Since extinction is likely when $r\ll 1$ (weak drug degradation) and vanishingly small when $r\lesssim 1$ and $N_0\gg 1$ (strong drug degradation), the crossover between extinction and surival, is expected when $N_0r \sim 1$. For  concreteness, we  define crossover of the survival-to-extinction transition as the regime satisfying $P_{\text{ext}}=(1-r)^{N_0}=1/2$, yielding the crossover relation  $a^*_{0,\bar{K}}\equiv a_{\text{th}}(N_0/\ln{2})^{\alpha \bar{K}}$
with $0<P_{\text{ext}}<1$ when $a_0\approx a^*_{0,\bar{K}}$.   The results of Fig.~\ref{fig:Pext_vs_ao_no-drug}(a) for $P_{\text{ext}}(a_0)$
with a constant carrying capacity ($\bar{K}=225$) show that $P_{\text{ext}}$ differs significantly from 0 and 1
for values of $a_0$ well below/above   $a^*_{0,\bar{K}}\approx 6.18$.

For switching $K(t)$, in Sec.~D (see Eqs.~(S15), (S16) and (S19)) of \cite{SM2026}, we show how to use Eq.~\eqref{eq:Pext_no-drug} to obtain $P_{\text{ext}}\approx P_{\text{ext}}^{(\infty)}, P_{\text{ext}}^{(0)}, P_{\text{ext}}^{(\rm{int})}$, for fast, slow and intermediate switching, respectively (see below) 

To assess the effects of EV on the population's fate, $N_0$ and the values of $\bar{K}$ are chosen to coincide with the average carrying capacity $\langle K\rangle$, i.e. 
\begin{equation}
\label{eq:N0}
N_0(\delta)=\bar{K}(\delta)=\langle K\rangle=\frac{1}{2}\left[K_+ + K_- +\delta (K_+ - K_- )\right],
\end{equation}
So, changing $\delta$ also changes $N_0$, $\bar{K}$ and the environmental switching bias with $N_0=K_{\pm}$ at $\delta=\pm1$; see Sec.~C.1 in \cite{SM2026}.
\paragraph{Extinction under time-switching carrying capacity: $P_{\text{ext}}$ vs $a_0$.} Having seen that $P_{\text{ext}}$ depends strongly on 
$a_0$ for constant $K$, we now study $P_{\text{ext}}$ vs $a_0$
when $K(t)$ is  the time-switching quantity defined by Eq.~\eqref{eq:K(t)}.
Simulation results of Fig.~\ref{fig:Pext_vs_ao_no-drug}(a) show that the transition and crossover from $P_{\text{ext}} \approx 0$ to $P_{\text{ext}} \approx 1$ depends non-trivially on  the switching parameters $(\nu,\delta$).

Many features of the extinction-to-survival transition
are captured by Eq.~\eqref{eq:Pext_no-drug}, and  Eqs.~(S15), (S16)  of \cite{SM2026},

and can be understood in terms of  $a^{*}_{0,\kappa}$ defined as
\begin{equation}
\label{eq:aocross}
a^{*}_{0,\kappa}\equiv a_{\text{th}}(N_0/\ln{2})^{\alpha \kappa}, \quad \text{where} \quad \kappa\equiv 
\begin{cases}
  \bar{K} & \text{when $K\equiv\bar{K}$ (constant $K$)}\\
 \mathcal{K}  & \text{when $\nu\gg 1$ (fast-switching $K$)}\\
 K_{\pm}  & \text{when $\nu\ll 1$ (slow-switching $K$)}.
\end{cases}
\end{equation}
Since $\alpha \kappa>0$, we always have $a_{0,\kappa}^*>a_{\text{th}}$.  When  $\kappa=\bar{K}$, we recover the constant-$K$ crossover relation. We first consider the limit of fast/slow environmental switching:
\begin{compactitem}
 \item When $\nu\gg1$, the fast-switching carrying capacity can be approximated by
 $K\approx \mathcal{K}$; see Eq.~\eqref{eq:Klim}. With
  $P_{\text{ext}}^{(\infty)}\approx P_{\text{ext}}$ given by Eq.~(S15) 
  and using Eq.~\eqref{eq:aocross}, we
 have $a^{*}_{0,\mathcal{K}}=(N_0/\ln{2})^{\alpha \mathcal{K}}$, yielding 
 $P_{\text{ext}}\approx 0 $ when $a_0<a^{*}_{0,\mathcal{K}}$ and  $P_{\text{ext}}\approx 1$ if $a_0>a^{*}_{0,\mathcal{K}}$, predicting that $P_{\text{ext}}(a_0)$ has a sigmoid shape
 centred around $a^{*}_{0,\mathcal{K}}$, in good agreement with the results of Fig.~\ref{fig:Pext_vs_ao_no-drug}(a).

 \item Under slow switching, population extinction occurs after a mean time scaling as $\langle K\rangle$; see Sec.~E 
 in \cite{SM2026}. Hence, when $\nu\ll 1/\langle K\rangle$, we can assume  $K\approx K(0)=K_{\pm}$ with probability $\frac{1\pm \delta}{2}$ during Phase I, and approximate  $P_{\text{ext}}$ by $P_{\text{ext}}^{(0)}$ given by Eq.~(S16).
 With
  Eq.~\eqref{eq:aocross}, we have $a^{*}_{0,K_-}$ and $a^{*}_{0,K_+}> a^{*}_{0,K_-}$ such that $P_{\text{ext}}\approx 0$ if $a_0<a^{*}_{0,K_-}$ and  $P_{\text{ext}}\approx 1$ when $a_0>a^{*}_{0,K_+}$. In the crossover regime,
   using Eq.\eqref{eq:Pext_no-drug} with $\bar{K}=K_+$,
  we have
$P_{\text{ext}}\approx (1+P_{\text{ext}}(a_0,N_0,K_+))/2$ where $a^{*}_{0,K_-}\lesssim  a_0\lesssim a^{*}_{0,K_+}$. When $a^{*}_{0,K_+}\gg a^{*}_{0,K_-}$, $P_{\text{ext}}(a_0,N_0,K_+))\approx 0$ for $a_0$ just above $a_{0,K_-}^*$, and  the crossover thus  consists of a plateau
$P_{\text{ext}}\approx \frac{1-\delta}{2}$ around
$a_0\gtrsim a_{0,K_-}^*$ followed by an increase of $P_{\text{ext}}$  until $P_{\text{ext}}\approx 1$ when $a_0\gtrsim a_{0,K_+}^*$. The shape of $P_{\text{ext}}(a_0)$ thus results from the weighted superposition
of two sigmoids centred at  $a_{0,K_-}^*$ and $a_{0,K_+}^*$ and has generally a nontrivial crossover region; see Fig.~\ref{fig:Pext_vs_ao_no-drug}(a).
\end{compactitem}
{\flushleft

When $\nu\sim 1$, $K(t)$ varies at an intermediate switching rate,
 and we use the approximation of Eq.~(S19) in Sec.~D.2 
 of \cite{SM2026}
 giving us $P_{\text{ext}}^{\rm (int)}\approx P_{\text{ext}}$  that accurately  reproduces the nontrivial shape of the survival-to-extinction transition in this regime.
}

\paragraph{Extinction under time-switching $K$: $P_{\text{ext}}$ vs $\delta$.}
We have seen that $N_0$ plays an important role in shaping the extinction-to-survival transition when $K=\bar{K}$ is constant. With $N_0(\delta)$ given by Eq.~\eqref{eq:N0}, the crossover condition $P_\text{ext}=(1-r)^{N_0(\delta^*_{\kappa})}=1/2$ defines $\delta_\kappa^*$ through

\begin{equation}
\label{eq:Nocross}
\left[1-r({\kappa})\right]^{K_+ + K_-+\delta_{\kappa}^*(K_+ - K_-)}
=\frac{1}{4}, \quad \text{where $r(a_0,{\kappa})\equiv \left(\frac{a_{\text{th}}}{a_0}\right)^{1/(\alpha \kappa)}$, }
\end{equation}
with $\kappa={\mathcal K}$ when $\nu\gg 1$,  $\kappa=K_{\pm}$ when $\nu\ll 1$, and $\kappa={\bar K}=\langle K\rangle$ when $K$ is constant, as in Eq.~\eqref{eq:aocross}. Solving Eq.~\eqref{eq:Nocross} for $\delta_{\kappa}^*$
allows us to characterise the extinction-to-survival transition:
\begin{compactitem}
 \item When $K=\bar{K}=\langle K\rangle$,  Eq.~\eqref{eq:Pext_no-drug} predicts  $P_\text{ext}(\delta)$ to be  a sigmoid  centred at  $\delta_{\langle K\rangle}^*$, with $P_\text{ext}(\delta)\approx 0,1$ when $\delta$ well above/below  $\delta_{\langle K\rangle}^*$. This prediction is in excellent agreement with the results of Fig.~\ref{fig:Pext_vs_ao_no-drug}(b) with $\bar{K}=\langle K\rangle=225$ in which case $\delta_{\langle K\rangle}^*\approx -0.13$.

 \item When $\nu\gg1$ (fast-switching $K$),  Eq.~(S15) 
 predicts $P_\text{ext}(\delta)$ to be a sigmoid centred around $\delta_{\mathcal{K}}^*$, with  $P_\text{ext}\approx P_\text{ext}^{(\infty)}\to 0, 1$
for $\delta$ far from
$\delta_{\mathcal{K}}^*$  with a crossover around $\delta_{\mathcal{K}}^*$. This prediction agrees well with the data of Fig.~\ref{fig:Pext_vs_ao_no-drug}(b) for $\nu=100$,  for which Eq.~\eqref{eq:Nocross} gives   $\delta^{*}_{\mathcal{K}}\approx 0.67$. 

 \item When $\nu\ll 1/\langle K \rangle$ (slow-switching $K$), as above, we can assume
 $K\approx K(0)= K_{\pm}$  with probability $\frac{1\pm \delta}{2}$ during Phase I. With
 $\delta^{*}_{K_-}$ and $\delta^{*}_{K_+}$ from Eq.~\eqref{eq:Nocross},  the shape of \(P_\text{ext}(\delta)\) is the weighted superposition of two sigmoids  centred at $\delta^{*}_{K_-}$ and  $\delta^{*}_{K_+}$. Since $-1\leq \delta\leq 1$, we distinguish four cases:
 \begin{compactitem}
  \item [(i)] If $-1<\delta^{*}_{K_+}<\delta^{*}_{K_-}<1$, 
  $  P_\text{ext}\approx
   \begin{cases}
    1 & \text{ when $\delta<\delta^{*}_{K_+}$ }\\
   \frac{1-\delta}{2} & \text{ when $\delta^{*}_{K_+} \lesssim \delta\lesssim \delta^{*}_{K_-}$, }\\
    0 & \text{ when $\delta>\delta^{*}_{K_-}$ }
   \end{cases}
  $
with crossover regimes  around $\delta\approx \delta^{*}_{K_+}$ and $\delta \approx \delta^{*}_{K_-}$ separated by the linear profile 
$P_\text{ext}\approx\frac{1-\delta}{2}$.

  \item [(ii)] If $\delta^{*}_{K_-}<1$ and $\delta^{*}_{K_+}<-1$, $
  P_\text{ext}\approx
   \begin{cases}
   \frac{1-\delta}{2} & \text{ when $\delta< \delta^{*}_{K_-}$ }\\
    0 & \text{ when $\delta>\delta^{*}_{K_-}$, }
   \end{cases}
  $
with crossover  around $\delta\approx \delta^{*}_{K_-}$.
   \item [(iii)] If $\delta^{*}_{K_-}>1$ and $\delta^{*}_{K_+}>-1$,  $
  P_\text{ext}\approx
   \begin{cases}
  1 & \text{ when $\delta< \delta^{*}_{K_+}$ }\\
    \frac{1-\delta}{2} & \text{ when $\delta^{*}_{K_+}<\delta$, }
   \end{cases}
  $
with crossover  around $\delta\approx \delta^{*}_{K_+}$.
      \item [(iv)] If $\delta^{*}_{K_-}>1$ and $\delta^{*}_{K_+}<-1$, $P_\text{ext}\approx\frac{1-\delta}{2}$ for $-1 \leq\delta\leq 1$. 
 \end{compactitem}
For the example of Fig.~\ref{fig:Pext_vs_ao_no-drug}(b) with $\nu=10^{-4}$,  Eq.~\eqref{eq:Nocross} gives $\delta^{*}_{K_-}>1$ and $\delta^{*}_{K_+}<-1$, and according to (iv), $P_\text{ext}\approx \frac{1-\delta}{2}$. 

 \item When $K$ is in the intermediate switching regime, $\nu\sim 1$, the approximation given by Eq.~(S19) of \cite{SM2026} reproduces the nontrivial shape of the transition, with  $P_{\text{ext}}^{\rm (int)}\approx P_{\text{ext}}$; see the results of  Fig.~\ref{fig:Pext_vs_ao_no-drug}(b) with $\nu=0.1$, yielding $P_{\text{ext}}^{(0)}\lesssim P_{\text{ext}}\approx P_{\text{ext}}^{\rm (int)}\lesssim P_{\text{ext}}^{(\infty)}$. 
\end{compactitem}

\vspace{3mm}

\begin{figure}[t]
\centering

    \begin{subfigure}[t]{0.7\linewidth}
        \raggedright
        \par\vspace{1mm}
        \centering
        \includegraphics[width=\linewidth]{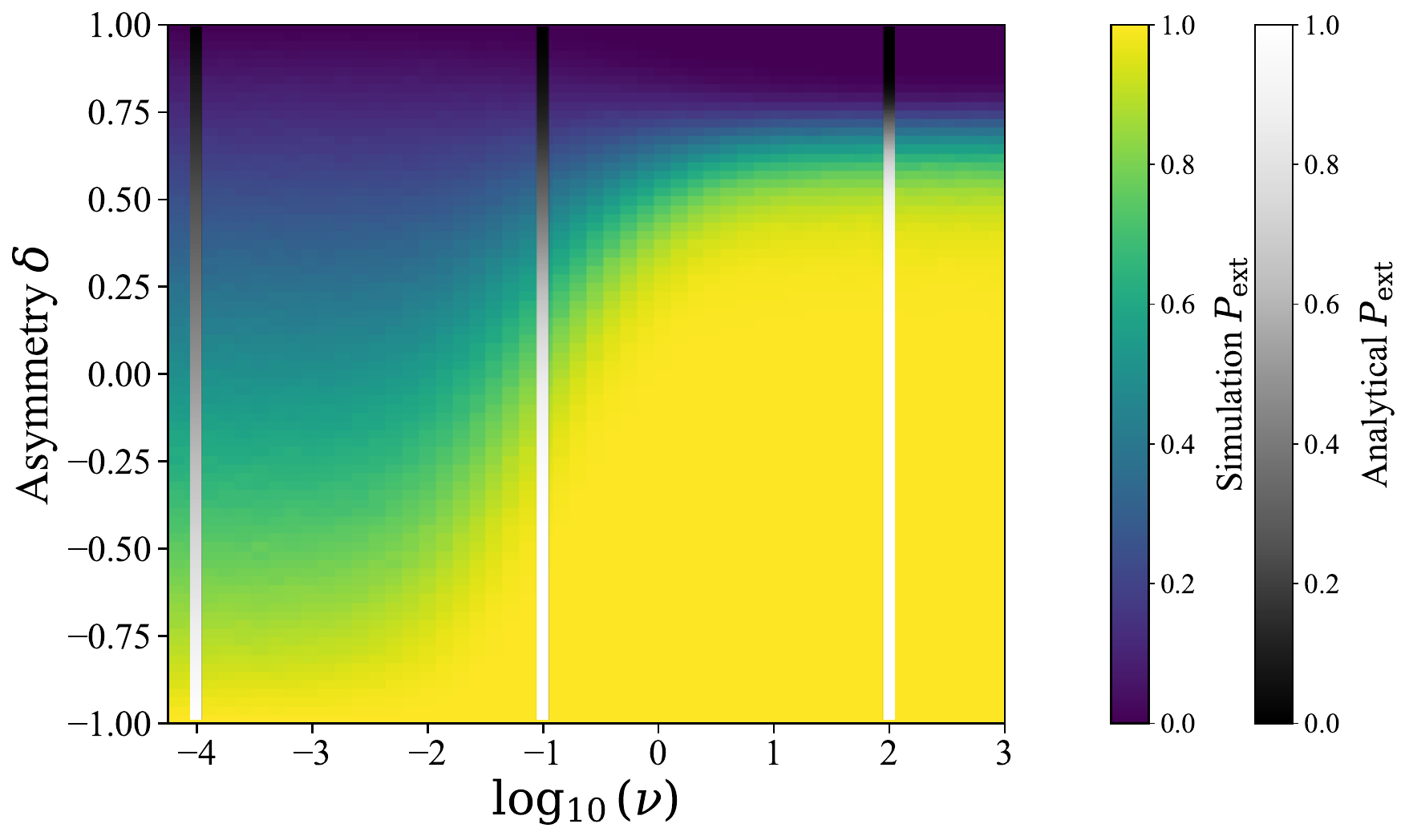}
        \label{fig:noinput_heatmap_sim}
    \end{subfigure}%
    \caption{ 
    Heatmap of $P_{\text{ext}}$  in the without-drug-input model with a switching carrying capacity as  a function of $\nu$ (switching rate) and $\delta$ (switching bias). The heatmap is obtained from stochastic simulations (see Sec.~C 
    of \cite{SM2026}). $K(t)$ is defined by Eq.~\eqref{eq:K(t)}. The values of $P_{\text{ext}}$ are colour-coded according to the yellow-blue vertical bar. The thick greyscale vertical lines, located at $\nu=10^{-4},10^{-1}, 10^2$, show the theoretical predictions
    of $P_{\text{ext}}^{(0,{\rm int},\infty)}$ 
    from Eqs.~(S15), (S16), and (S19) of \cite{SM2026}, whose values are coded according to the rightmost greyscale vertical bar.
     Parameters  are: $\alpha=1.4\cdot 10^{-3}$, $a_{\text{th}}=1$,  $a_{0}=5$,
     $K_- = 50$, $K_+ = 400$.}
    \label{fig:Figheatmaps_no-drug}
\end{figure}

Further insight into the influence of the temporal switching of $K$ on $P_{\text{ext}}$ is provided by the $(\nu,\delta)$-heatmap of Fig.~\ref{fig:Figheatmaps_no-drug}, in which the regions where $P_{\text{ext}}\approx 1$ (extinction-dominated) are shown in yellow, and $P_{\text{ext}}\approx 0$ in the dark blue (survival-dominated) regions. The extinction-to-survival transition occurs in the greenish band
whose shape and width varies nontrivially with $\nu$ and $\delta$.
A vertical cut through the heatmap gives   $P_{\text{ext}}(\delta)$ for fixed $\nu$, showing how
$P_{\text{ext}}$ varies when $\delta$ is raised from $\delta=-1$ to $\delta=1$. This also corresponds to increasing $N_0$ from $N_0=K_-$  to $N_0=K_+$. A horizontal cut  shows how $P_{\text{ext}}$ varies at fixed $\delta$, and hence at constant $N_0$, when $\nu$ is increased across the slow, intermediate and fast switching regimes. In Fig.~\ref{fig:Figheatmaps_no-drug},  Phase I dynamics is dominated by extinction events across all values of $\nu$ when $\delta$ is close to $-1$, while  the population generally survives Phase I when  $\delta$ is close to $1$.
For $\nu\gg 1$,
the yellow-to-blue transition occurs around a sharp value $\delta\approx \delta_{{\mathcal K}}^*$, in line with the sigmoid-shaped profile of $P_{\text{ext}}$ of  Fig.~\ref{fig:Pext_vs_ao_no-drug}(b). When  $\nu\ll 1$, the yellow-to-blue transition
from $P_{\text{ext}}\approx 1$ to  $P_{\text{ext}}\approx 0$
occurs gradually through a broad greenish band
corresponding to the linear dependence $0<P_{\text{ext}}<1$
for $-0.75\lesssim \delta \lesssim 0.75$, in accord with Fig.~\ref{fig:Pext_vs_ao_no-drug}(b). The intermediate switching regime $\nu\sim 1 $ is characterised by a greenish crossover band that becomes thinner as $\nu$ increases and the fast switching regime is approached.
The heatmap includes greyscale bars at $\nu=10^{-4}, 10^{-1}, 10^2$ showing that the theoretical predictions from $P_{\text{ext}}^{(0,\infty,{\rm int})}$ given by Eqs.~(S15), (S16), and (S19)  of \cite{SM2026} reproduce well the simulation results for $-1\leq \delta\leq 1$.

\section{Extinction in Phase I of the chemostat model}
\label{Section:Chemostat}
In the chemostat model, the continuous  inflow and outflow of drug  ($b_{\rm in}>0$,  $b_{\rm out }>0$)  leads to different extinction/survival scenarios with respect to the model with $b_{\rm in}=b_{\rm out }=0$.  In particular, we shall see that in the chemostat model, EV and DF can cause the extinction of a population that has previously reached Phase II, by pushing it back to Phase I. Moreover, the relaxation in Phase I occurs on different -- generally shorter -- timescale than when $b_{\rm in}=b_{\rm out }=0$.
In what follows, we address these points in detail. As in Sec.~\ref{Section:No-drug},
we focus on $P_{\text{ext}}\equiv \mathbb{P}\left(t_\text{ext}<\infty\right)$ and consider  $N_0\gg 1$ and $K\gg 1$. This allows us to ignore extinction events arising in Phase II after an unobservable large time~\cite{assaf2017,AM10,AM11}.
We concentrate on  extinction  occurring in Phase I. In $10^4$ simulations per parameter set, we compute  $ P_{\text{ext}}^{I}\equiv \mathbb{P}\left(t_\text{ext}|a(t_\text{ext})\geq a_{\text{th}}\right)$ which counts all extinctions taking place in Phase I since we have never observed any Phase II extinction events  within the maximum times, $t_{M}=2500$ and $t_M'=10t_M$, used in the simulations (Sec.~C 
in \cite{SM2026}), yielding  $P_{\text{ext}}^{I}\approx P_{\text{ext}}$. As discussed in Sec.~\ref{Sec:ExtChem}, $P_{\text{ext}}^{I}$  includes extinction events taking place in Phase I  after the population returns from Phase II. In addition to $P_{\text{ext}}$ and $P_{\text{ext}}^{I}$, the mean time for extinction in Phase I is analysed in Sec.~E
 of \cite{SM2026}.

\subsection{Mean-field analysis of the chemostat model}
\label{Sec:MF_chem}

For the chemostat model subject to $\bar{K}\gg 1$, the mean-field dynamics in Phase I, which ignores fluctuations, is defined by the differential equations
\begin{equation*}
 \label{eq:MF-N-PhaseI-chem}
\dot{N}(t)=T_N^+ -T_N^-=
         -\frac{N^2(t)}{\bar{K}} \quad \text{and} \quad
        \dot{a}(t)=b_{\rm out}[R-a(t)]-\alpha N(t)a(t), \quad \text{where $a(t)\geq a_{\text{th}}$ and $R\equiv \frac{b_{\rm in}}{b_{\rm out}}$,}
\end{equation*}
and  initial conditions are $a(0)=a_0>a_{\text{th}}$, $a_0>R$,  $N(0)=N_0>0$.
The Phase I mean-field dynamics is thus characterised by $N(t)=N_0/(1+N_0 t/\bar{K})$; see Eq.~\eqref{eq:MFsol-N-PhaseI-nodrug},
leading to two possible  scenarios:
\begin{compactitem}
 \item[(i)] either $a\to a_{\infty}=R$ when $N(t)\to 0$ leading to population extinction while $a\geq a_{\text{th}}$ (see Fig.~\ref{fig:Fig1}(c));
\item[(ii)] or $a(t)$ drops to $a=R/[1+\alpha N/b_{\rm out}]<a_{\text{th}}$  while $N>0$, in which case  the population survives Phase I and reaches Phase II where
$N(t)\stackrel{t\to \infty}{\rightarrow}\bar{K}$ and
 $a\stackrel{t\to \infty}{\rightarrow}a_{\infty}=R/[1+\alpha \bar{K}/b_{\rm out}]$ 
 (see Fig.~\ref{fig:Fig1}(d) and Sec.~\ref{Sec:PhaseII}).
\end{compactitem}
In Scenario (i) the dynamics takes place entirely in Phase I where the microbial population gets extinct; see Fig.~\ref{fig:Fig1}(c). In Scenario (ii) the population survives Phase I and reaches Phase II where it recovers and grows logistically; see Fig.~\ref{fig:Fig1}(d) and Sec.~\ref{Sec:PhaseII}.
 Which of these scenarios occurs  depends non-trivially on $R$ and the other parameters. 
 \begin{compactitem}
  \item[-] If $R<a_{\text{th}}$, antimicrobial supply is insufficient to keep the drug concentration above $a_{\text{th}}$: the antibiotic is efficiently degraded and $a(t)$ reaches $a_{\text{th}}$ after a finite time $t^*$, such that $a(t^*)=a_{\text{th}}$, while $N(t^*)>0$. Therefore, $R<a_{\text{th}}$ after $t>t^*$ leads to Scenario (ii).
  \item[-] When $R>a_{\text{th}}$, both scenarios can occur.  
  Scenario (ii) sets in  if the outcome of Phase I is
  $a(t^*)=a_{\text{th}}$ while $N(t^*)$ is still large enough ($N(t^*)>N_c$, see below) to set the drug concentration below  $a_{\text{th}}$.  Otherwise, Scenario (i) ensues.
 \end{compactitem}

 To determine the conditions for Scenario (ii) to occur when 
 $R>a_{\text{th}}$, we need to find the critical condition for $a(t)$ to reach  $a_{\text{th}}$.
 The critical  trajectory $a(t)$ is tangent to $a_{\text{th}}$ at a time $t_c$ such that
$a(t_c)=a_{\text{th}}$, $N(t_c)=N_c$ and  $\dot{a}|_{a(t_c)=a_{\text{th}}, N(t_c)=N_c}=0$. With  Eq.~\eqref{eq:ABeq-chem}, this gives $b_{\rm out}[R-a_{\text{th}}]-\alpha N_c a_{\text{th}}=0$, yielding  
 \begin{equation}
 \label{eq:Nc}
 N_c=\frac{b_{\rm out}}{\alpha a_{\text{th}}}\left(R
 - a_{\text{th}}
 \right),
\end{equation}
 where $N_c\equiv N(t_c)>0$ is the minimum microbial population size required at the $a_{\text{th}}$ to prevent $a$ from remaining above $a_{\text{th}}$. If $N(t^*)>N_c$ at $t^*$, defined by $a(t^*)=a_{\text{th}}$ (and $N_0>N_c$; see below), we have $t^*<t_c$ and $\dot{a}<0$ at  $a_{\text{th}}$, leading to Scenario (ii), i.e. population survives Phase I. If $N(t^*)<N_c$,  Scenario (i) arises and  $N(t)$ remains in Phase I ($a\geq a_{\text{th}}$) where there is extinction. The critical trajectory, defined by $N_c$ and $t_c$, is associated with a  critical carrying capacity $\bar{K}_c$ via $N_c=N_0/(1+(N_0/\bar{K}_c)t_c)$; see Eq.~\eqref{eq:MFsol-N-PhaseI-nodrug}. When $R>a_{\text{th}}$ and $N_0>N_c$, the critical trajectory therefore satisfies $a(t_c)=a_{\text{th}}$ and is
 obtained by solving
\begin{align}
a_{\text{th}}
&=
e^{-b_{\rm out}t_c}
\left(1+\frac{N_0t_c}{\bar{K}_c}\right)^{-\alpha \bar{K}_c}
\left[
a_0+
Rb_{\rm out}
\int_0^{t_c}
e^{b_{\rm out}s}
\left(1+\frac{N_0s}{\bar{K}_c}\right)^{\alpha \bar{K}_c}
ds
\right],
\label{eq:Kc_explicit}
\end{align}
with $t_c=\bar{K}_c(N_c^{-1}-N_0^{-1})$ and $N_c$ given by Eq.~\eqref{eq:Nc}.
The numerical solution of Eq.~\eqref{eq:Kc_explicit} allows us to obtain $(N_c,t_c,\bar{K}_c)$, giving us the explicit conditions under which  Scenarios (i) or (ii) occur when  
 $R>a_{\text{th}}$:
 \begin{compactitem}
  \item If $\bar{K}>\bar{K}_c$ and $N_0>N_c$, we have  $a(t^*)=a_{\text{th}}$ for
 $t^*<t_c$ and $N(t^*)>N_c$. This ensures that Scenario (ii) occurs: the population survives Phase I and reaches Phase II after a time $t^*={\cal O}(1/b_{\rm out})$.
Since $N$ decreases with $t$ in Phase I,  $N_0>N_c$ is necessary to satisfy the condition $N(t^*)>N_c$.
  \item If $\bar{K}< \bar{K}_c$, Scenario (i) occurs: the population remains in Phase I where DFs cause its extinction  after a time $t_{\text{ext}}$; see Sec.~E 
  of \cite{SM2026}.
 \end{compactitem}
 
Intuitively,  increasing the carrying capacity slows the population decline in Phase I. The population is therefore sufficiently large for long enough to cause a rapid degradation of the antibiotic.
 For $R>a_{\text{th}}$  and $\bar{K}>\bar{K}_c$ (with $N_0>N_c$), $a(t)$ reaches $a_{\text{th}}$ while $N>N_c$, which drives $a$ below $a_{\text{th}}$, allowing the population to reach Phase II. When $R<a_{\text{th}}$ or $R>a_{\text{th}}$
and $\bar{K}< \bar{K}_c$,  
 the population decline in Phase I is quick enough for  $N<N_c$, and in this case the drug degradation is insufficient to overcome the antibiotic inflow. This leads to  $a>a_{\text{th}}$ and the population extinction  in Phase I.
According to this mean-field analysis, when $R>a_{\text{th}}$, 
there is  a sharp transition between population extinction when
$\bar{K}<\bar{K}_c$, and its recovery if  $\bar{K}>\bar{K}_c$.
Below, we show how stochasticity alters this picture, particularly when $K\approx \bar{K}_c$ and $N\approx N_c$,  with $R\gtrsim a_{\rm th}$.
DFs generally smooth the deterministic extinction-to-survival  transition, while environmental switching can further modify the shape and location of the transition. DFs can also lead to re-crossing the threshold  leading to a return in Phase I contributing to increase $P_{\text{ext}}$; see below.

\subsection{Extinction-survival transition in the chemostat model}
\label{Sec:ExtChem}

Here, we study how $P_{\text{ext}}^{\rm I}$ of the chemostat model depends on  $R$ and on $N_0$ through $\delta$.

\begin{figure*}[h!]
    \centering
    \begin{subfigure}[t]{0.49\linewidth}
        \raggedright
       \textnormal{(\textit{a})}
        \par\vspace{1mm}
        \centering
        \includegraphics[width=\linewidth]{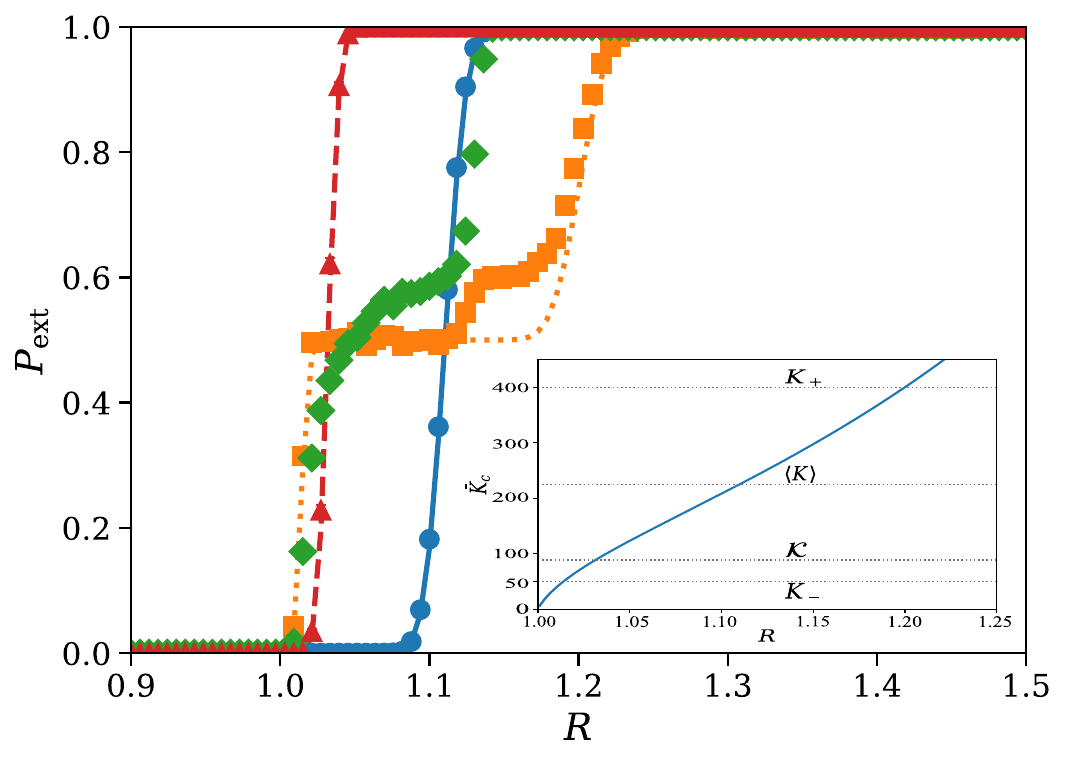}
        \label{fig:chemostat_EP}
    \end{subfigure}
   \begin{subfigure}[t]{0.49\linewidth}
        \raggedright
       \textnormal{(\textit{b})}
        \par\vspace{1mm}
        \centering
        \includegraphics[width=\linewidth]{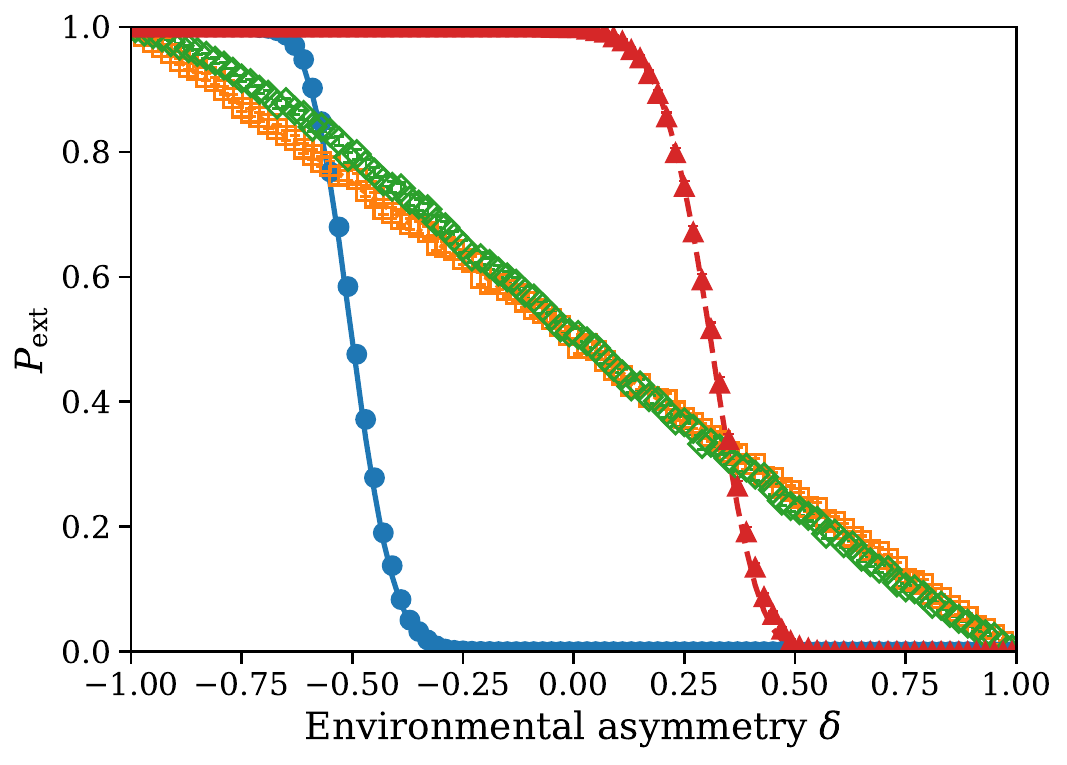}
        \label{fig:chemostat_EP}
    \end{subfigure}
    \begin{subfigure}[t]{0.45\linewidth}
        \raggedright
        \textnormal{(\textit{c})}
        \par\vspace{1mm}
        \centering
        \includegraphics[width=\linewidth]{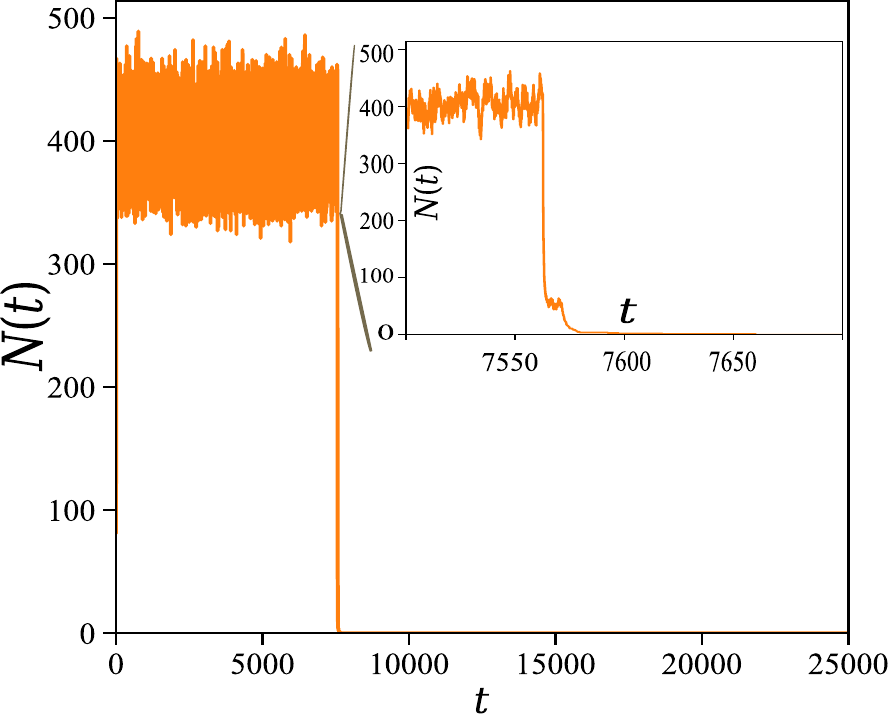}
        \label{fig:chemostat_MET}
    \end{subfigure}
    \begin{subfigure}[t]{0.45\linewidth}
        \raggedright
        \textnormal{(\textit{d})}
        \par\vspace{1mm}
        \centering
        \includegraphics[width=\linewidth]{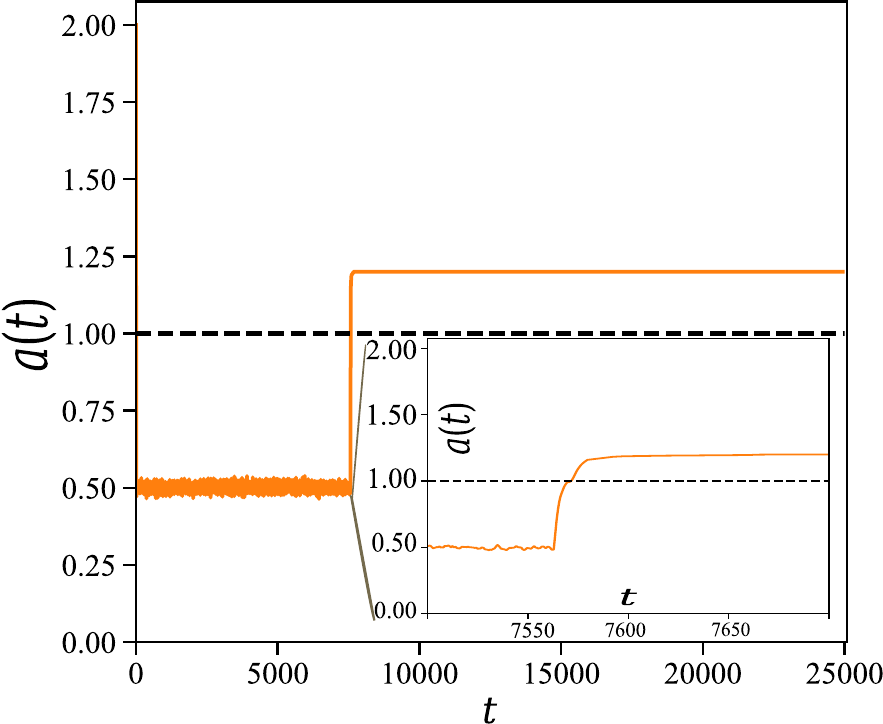}
        \label{fig:chemostat_MET}
    \end{subfigure}
   \caption{ $P_{\text{ext}}$ vs. $R=b_{\rm{in}}/b_{\rm{out}}$ in (a) and $P_{\text{ext}}$ vs. $\delta$ in (b) for the chemostat model with time-switching $K$ at $t_M=2500$. Symbols are stochastic simulations
    obtained after $t_M$: $\nu=100$ (triangles,  dashed lines, red), $\nu=10^{-4}$ (squares,  dotted lines, orange), $\nu=0.1$ (diamonds, green).
    Lines are from Eqs.~(S22)-(S24) in Sec.~D.3 of \cite{SM2026}.
    $K(t)$ is defined by Eq.~\eqref{eq:K(t)} and $N_0=\langle K\rangle$;  see Eq.~\eqref{eq:N0}. Results with $K=\bar{K}=\langle K\rangle$ constant are also shown (circles, solid lines, blue).
    (a) $P_{\text{ext}}$ vs. $R$
     for $\delta=0$ and different $\nu$ values and $K=\bar{K}=\langle K\rangle$. Inset: critical $\bar{K}_c$ vs. $R$; see  Eq.~\eqref{eq:Kc_explicit} and Sec.~\ref{Sec:MF_chem}. Dotted lines   show $\bar{K}_c=K_-,{\cal K},\langle K\rangle,K_+$ (bottom to top), whose intersections with $\bar{K}_c$ gives  $R_{c,\bar{K}_c}$; see text.
    (b)  $P_{\text{ext}}$ vs. $\delta$
     for different different $\nu$ values and $K=\bar{K}=\langle K\rangle$. when $b_{\rm in}=0.42$,  $b_{\rm out}=0.4$. In (a) and (b), the error bars are almost unnoticeable.
    (c) and (d) Sample paths of $N(t)$ and $a(t)$ (for $t_M'=10t_M$)
    illustrating threshold re-crossing and return to Phase I under slow-switching $K(t)$, when $\nu=10^{-4}, \delta=0$ and $R=1.2$.
    (c)
    Upon leaving Phase I, the population reaches Phase II (at $t\approx 3.8$, not visible) where $N\approx K_+$ until a switch to $K=K_-$. Then $N\approx K_-$ until the threshold is re-crossed around $t\approx 7570$, and the population returns to Phase I where it rapidly goes extinct. Inset: blow-up showing $N\approx K_+$ until $t\approx 7550$, then $N\approx K_-$  and  $N=0$ around $t\approx 7570$
    (d) After the first crossing of $a_{\text{th}}$ at $t\approx 3.8$,  $a\approx 0.5$ until the carrying capacity switches to $K=K_-$
    and quickly re-crosses $a_{\text{th}}$ from below around $t\approx 7570$.
     Inset: blow-up showing $a\approx 0.5$ for  $t\approx 3.8-7550$ and the re-crossing of $a_{\text{th}}$  at $t\approx 7570$.  (Dashed lines show $a=a_{\text{th}}$).
     Other parameters  are $\alpha=1.4\cdot 10^{-3}$,   $K_-=50$, $K_+=400$, $a_{\text{th}}=1$,  $a_0=2$. 
    }
    \label{fig:Pext_vs_R_chem}
\end{figure*}

In the simulations presented in this section, we focus on $P_{\text{ext}}$ in Phase I. Having found $P_{\text{ext}}\approx P_{\text{ext}}^{I}$ in all our examples, for  simplicity, we often make no explicit distinction between $P_{\text{ext}}^{I}$ and $P_{\text{ext}}$.
When $N_0$ is finite, fluctuations can be responsible for 
some trajectories $N(t)$ having reached Phase II to return to Phase I where they can eventually go extinct. While these returning trajectories contribute to $P_{\text{ext}}^{I}$, they are ignored from our analytical computation which focuses on  $\widetilde{P}_{\text{ext}}^{I}\equiv \mathbb{P}(t_{\text{ext}}<t^*)$, where $t^*={\rm inf}\left\{t\geq 0:  a(t)<a_{\text{th}}\right\}$ is the randomly distributed  time when $a(t)$ {\it first} crosses $a_{\text{th}}$ (with the convention $t^*=\infty$ when the threshold is never crossed) \footnote{We remember that in the mean-field analysis $t^*$ is determined by solving Eq.~\eqref{eq:ABeq-chem}, interpreted as an ordinary differential equation, for $a(t^*)=a_{\text{th}}$.}.
$\widetilde{P}_{\text{ext}}^{I}$ is therefore the probability of population extinction without ever leaving Phase I.
In most examples,  we have  $\widetilde{P}_{\text{ext}}^{I}\approx P_{\text{ext}}^{I}\approx P_{\text{ext}}$, with some  notable exceptions in Fig.~\ref{fig:Pext_vs_R_chem} that are discussed below.
As in Sec.~\ref{Section:No-drug}, we consider $N_0=\bar{K}=\langle K\rangle$; see Eq.~(\ref{eq:N0}).

In Sec.~D.3
of \cite{SM2026}, we show that, using the Markov property of the process $\{N(t),a(t)\}$,
we can obtain the probability $\widetilde{P}_{\text{ext}}^{I}$ when the carrying capacity $K=\bar{K}$
is constant as the solution of the first-step backward recursion (S22). The comparison with the simulation results of
Fig.~\ref{fig:Pext_vs_R_chem}(a,b) shows that the solution of Eq.~(S22)
is a good approximation  of
 of $P_{\text{ext}}$, with some minor deviations in the crossover regime where DFs can lead to re-crossing the  threshold, which is ignored by  Eq.~(S22). In Sec.~D.3
of \cite{SM2026}, we  also show how approximations of $\widetilde{P}_{\text{ext}}^{I}$  under a fast- and a slow-switching $K(t)$, respectively given  by Eqs.~(S23) and (S24), can be obtained from similar  first-step backward recursions.

\paragraph{Extinction  under time-switching carrying capacity: $P_{\text{ext}}$ vs $R$.} Since the 
the ratio $R=b_{\rm in}/b_{\rm out}$ greatly influences the population extinction; see Sec.~\ref{Sec:MF_chem}, we have computed $P_{\text{ext}}$ vs $R$ (keeping $b_{\rm out}$  constant) when $K$ is a constant or varies  according to
Eq.~\eqref{eq:K(t)}.

Simulation results of Fig.~\ref{fig:Pext_vs_R_chem}(a) show that a transition from
$P_{\text{ext}}(R)\approx 0$ to  $P_{\text{ext}}(R)\approx 1$ occurs
for $R\gtrsim a_{\text{th}}$, with the location  and  shape of the transition changing non-trivially with $\nu$.
Insight into these results can be gained from the mean-field analysis of Sec.~\ref{Sec:MF_chem}. When $R<a_{\text{th}}$, we expect $a(t)$ to reach  $a_{\text{th}}$ while $N>0$, leading to the population survival and  recovery in Phase II. This is confirmed by Fig.~\ref{fig:Pext_vs_R_chem}(a), where $P_{\text{ext}}(R)\to 0$ when $R<a_{\text{th}}$. Since $a_{\text{th}}$ is the scMIC in this model~\cite{verdon2024habitat,Artemova2015}, when $R<a_{\text{th}}$
$a(t)$ settles below the scMIC allowing the population to survive  Phase I. 
When $R$ is sufficiently above $a_{\text{th}}$, we expect $N$ to rapidly be below $N_c$ while $a\geq a_{\text{th}}$, leading to population extinction. In Fig.~\ref{fig:Pext_vs_R_chem}(a), we indeed find $P_{\text{ext}}\to 1$  and $N\to 0$  when $R$ is well above $a_{\text{th¸}}$. In the crossover regimes
where $R$ is just above $a_{\text{th}}$ and
$0<P_{\text{ext}}<1$, $P_{\text{ext}}$ depends non-trivially on how $K$ varies temporally.

To analyse the survival-to-extinction  transition and how $P_{\text{ext}}$ varies around $R\gtrsim a_{\text{th}}$ in the case  $K=\bar{K}$, we  use the mean-field analysis and notice from Eq.~\eqref{eq:Nc} that  
 $N_c$ and $\bar{K}_c$  increase with $b_{\rm in}=Rb_{\rm out}$ when $b_{\rm out}$ is kept fixed. For the examples of Fig.~\ref{fig:Pext_vs_R_chem}, $\bar{K}_c$ is thus an increasing function of $R$; see the inset of
 Fig.~\ref{fig:Pext_vs_R_chem}(a). Hence, each value $\bar{K}$  corresponds to a critical  $\bar{K}_c$ for a  ratio $R_c$, i.e. $\bar{K}=\bar{K}_c(R)$. Inverting this relation gives us the critical value of $R$ as  $R_{c,\bar{K}}=\bar{K}_c^{-1}(\bar{K})>a_{\text{th}}$; see  inset of
 Fig.~\ref{fig:Pext_vs_R_chem}(a). According to the mean-field analysis of Sec.~\ref{Sec:MF_chem}, we expect $P_{\text{ext}}\to 0$ when  $R< R_{c,\bar{K}}$, $P_{\text{ext}}\to 1$ if  $R> R_{c,\bar{K}}$, and $0\lesssim P_{\text{ext}}\lesssim 1$ when $a_{\text{th}}<R\lesssim R_{c,\bar{K}}$. 
 Note that increasing $b_{\rm out}$ and $b_{\rm in}$
while keeping the ratio $R$ constant, increases the value of $K_c$.
  In the example of Fig.~\ref{fig:Pext_vs_R_chem}(a) with  $\bar{K}=225$, 
the mean-field analysis predicts  $R_{c,\bar{K}}\approx 1.11$, which approximately corresponds to the centre of the sigmoid-shaped  $P_{\text{ext}}(R)$ found in Fig.~\ref{fig:Pext_vs_R_chem}(a), and is well captured by the solution of Eq.~(S22) of \cite{SM2026}.
 This reasoning can be adapted to the survival to survival-to-extinction transition when the carrying capacity is a fast- or slow-switching quantity:
 \begin{compactitem}
  \item For a fast-switching $K$  ($\nu\gg1$), we have $K\approx \mathcal{K}$; see Eq.~\eqref{eq:Klim}. The critical value of $R$  is thus   $R_{c,\mathcal{K}}=K_c^{-1}(\mathcal{K})$,  yielding
  a sigmoid-shaped profile for $P_{\text{ext}}(R)$ centred at $R_{c,\mathcal{K}}$
  and a   crossover around $a_{\text{th}} \lesssim R\lesssim R_{c,\mathcal{K}}$. For 
the example of Fig.~\ref{fig:Pext_vs_R_chem}(a) with  $\nu=100$, this predicts $R_{c,\mathcal{K}}\approx 1.03$, in good agreement with the simulation results reproduced by the solution of Eq.~(S23).
  \item For a slow-switching $K$  ($\nu\ll1/\langle K\rangle$), we have $K\approx K(0)=K_{\pm}$
  with probability  $\frac{1\pm\delta}{2}$ during Phase I.
  In this case, we have two critical ratios: $R_{c,K_{\pm}}=K_c^{-1}(K_{\pm})$, with $R_{c,K_{\pm}}<R_{c,K_{+}}$,  and $P_{\text{ext}}(R)$ results from the weighted superposition of two sigmoid functions centred at  $R_{c,K_{-}}$ and  $R_{c,K_{+}}>R_{c,K_{-}}$.
  The survival-to-extinction transition  under slow switching is thus expected to have a staircase shape, including a plateau and two crossovers: $P_{\text{ext}}\approx 0$ for $R<R_{c,K_{\pm}}$,  $P_{\text{ext}}\approx \frac{1-\delta}{2}$ for $R_{c,K_{-}}\lesssim R \lesssim R_{c,K_{+}}$, and $P_{\text{ext}}\approx 1$ for $R>R_{c,K_{+}}$.
  In the example of Fig.~\ref{fig:Pext_vs_R_chem}(a) with  $(K_-,K_+,\nu,\delta)=(50,400,10^{-4},0)$, we find $R_{c,K_{-}}\approx 1.01$ and $R_{c,K_{+}}\approx 1.2$. The predicted
  three-step transition profile is in agreement with the solution of Eq.~(S24), but agrees only partly with simulation results.
  In Fig.~\ref{fig:Pext_vs_R_chem}(a), for $1.14\lesssim R \lesssim  1.2$, we indeed find
  $P_{\text{ext}}\approx 0.6$ instead of $0.5$. As elaborated below and in Sec.~H of \cite{SM2026}, the additional contribution to  extinction probability stems from  extinction events in Phase I  after returns from Phase II that are ignored by  Eq.~(S24) 
   (dotted orange line) and the mean-field analysis.
  \item For intermediate-switching $K$, with $\nu\sim b_{\rm out}={\cal O}(1)$,
  we still have  $P_{\text{ext}}\approx 0$ when $R<R_{c,K_-}$ and  $P_{\text{ext}}\approx 1$ for $R>R_{c,K_{+}}$. In this case, $P_{\text{ext}}$ and the shape of  the survival-to-extinction transition cannot be obtained from the mean-field analysis or  a backward  recursion. Returns to Phase I from Phase II occurs
  also  in this intermediate-switching regime and contribute to $P_{\text{ext}}$; see Sec.~H in \cite{SM2026}.
 \end{compactitem}
\vspace{2mm}

 The additional contribution to $P_{\text{ext}}$ found
 in Fig.~\ref{fig:Pext_vs_R_chem}(a) under slow-switching $K$ when $1.14\lesssim R \lesssim  1.2$  is a striking signature of the joint effect of EV  and DFs. When $\nu\ll 1$, and
 $R_{c,K_{-}}<R<R_{c,K_{+}}$, with  $K_+\gg K_-$ and $K_-\sim N_c$, it is likely that simulations starting with $K(0)=K_+$  survive Phase I and reach Phase II. There, $a\approx R/(1+\alpha K_+/b_{\rm out})$ until $K(t)$ switches from $K_+$ to $K_-$. When this happens, $a$ suddenly increases to $a\approx R/(1+\alpha K_-/b_{\rm out})$ which can be very close to $a_{\text{th}}$ (just below or above $a_{\text{th}}$).   When $a$ is just below $a_{\text{th}}$, DFs  can  lead $a$ to cross back the threshold  and the population returns into Phase I where it dies out; see Fig.~\ref{fig:Pext_vs_R_chem}(c,d) and also Figs.~S8 and S9 in \cite{SM2026}.
 When $\nu\ll 1$, this threshold back-crossing and return to Phase I occurs
 in a  time $t\gtrsim t_M$, observable in our simulations,
 when
 $R\approx a_{\text{th}}(1+\alpha K_-/b_{\rm out})$ and $N_c\approx K_-$, i.e. when $K_-$ is close to the critical population size defined by Eq.~\eqref{eq:Nc}. In  Fig.~\ref{fig:Pext_vs_R_chem}(a,c,d), $N_c= K_-=50$ when $R=1.175$, which is indeed a value for which $P_{\text{ext}}(R)\approx 0.6$. In fact, this is a transient fluctuation-driven phenomenon:  the more time is spent in Phase II, the more likely are  $K_+ \to K_-$
 switches. These, when $R\approx a_{\text{th}}(1+\alpha K_-/b_{\rm out})$, drive the population back into Phase I where it dies out in an observable time. After long enough,
 $P_{\text{ext}}\approx 1$ when $R\approx a_{\text{th}}(1+\alpha K_-/b_{\rm out})$ and $\nu\ll1$ , as shown in Fig.~S10 in
 Sec.~H 
 of \cite{SM2026}.
 In all our simulations, we have observed at most one threshold re-crossing always followed by  extinction in Phase I (Sec.~H 
 in \cite{SM2026}).
 The additional contributions  to $P_{\text{ext}}$
 are not captured by the first-step analysis of Sec.~D.3 
 in \cite{SM2026}, yielding  
 ${P}_{\text{ext}}\approx {P}_{\text{ext}}^{I}>\widetilde{P}_{\text{ext}}^{I}$ around $R\approx a_{\text{th}}(1+\alpha K_-/b_{\rm out})$ and $\nu\ll1$.
 As illustrated in Figs.~S8(a)  of \cite{SM2026},
 a similar phenomenon can occur 
under intermediate switching after a sequence of $K_+   \leftrightarrow K_-$ switches in Phase II. In  fact, threshold re-crossing and return to Phase I also occurs in the other regimes (and for $K=\bar{K}$) but on a much longer timescale than $t\sim t_M$.

When $b_{\rm in}>0, b_{\rm out}>0$,  the antimicrobial concentration keeps fluctuating  after the population has reached the Phase II. In Sec.~F of \cite{SM2026}, we discuss the long-time  average of $a(t)$ as a  function of $R$.

\paragraph{Extinction  under time-switching carrying capacity: $P_{\text{ext}}$ vs $\delta$.} We have also studied the  dependence of $P_{\text{ext}}$ on $N_0$
via Eq.~(\ref{eq:N0}) by computing
$P_{\text{ext}}(\delta)$ 
In the examples of Fig.~ \ref{fig:Pext_vs_R_chem}(b), we vary $\delta$ and consider
  different values of $\nu$ (and $K=\bar{K}$),
keeping  all the other parameters fixed. %
In the simulations of Fig.~
 \ref{fig:Pext_vs_R_chem}(b),  $P_{\text{ext}}(\delta)$ undergoes a sharp extinction-to-survival transition for constant $K$ or varies at high rate, while $P_{\text{ext}}(\delta)$ decreases almost linearly with $\delta$ under slow and intermediate switching.
 The first-step recursion Eqs.~(S22)-(S24) (Sec.~D.3) in \cite{SM2026}) reproduce accurately  $P_{\text{ext}}(\delta)$ when $K=\bar{K}$ constant,  and, since threshold recrossing is unlikely for the parameters of Fig.~\ref{fig:Pext_vs_R_chem}(b), also in the different switching regimes.
We can use the mean-field analysis to gain some  insight into $\delta$-dependence of
 $P_{\text{ext}}$: the constant carrying capacity $K=\bar{K}$ corresponds to  the critical  supply-to-removal ratio $R_{c}=\bar{K}_c^{-1}(\bar{K})$; see inset of Fig.~\ref{fig:Pext_vs_R_chem}(a). Here, we have $\bar{K}=\langle K\rangle= \frac{1}{2}(K_+ + K_-+\delta(K_+ - K_-))$. Equating $\langle K\rangle=\bar{K}_c (R_{c})$ and solving for $\delta$ gives the critical value $\delta_{\bar{K}}^*=[2\bar{K}_c(R_{c})-(K_+ + K_-)]/(K_+ - K_-)$. This  predicts
  $P_{\text{ext}}\to 1$ if $\delta<\delta_{\bar{K}}^*$ and $P_{\text{ext}}\to 0$ when $\delta>\delta_{\bar{K}}^*$, with transition around $\delta \approx \delta^*_{\bar{K}}$.  In  Fig.~
 \ref{fig:Pext_vs_R_chem}(b), where $R=1.05$ and $\bar{K}=225$,   we have $\bar{K}_c(1.05)\approx 123.3$, giving  $\delta^*_{\bar{K}}\approx -0.58$, which is in good agreement with  the simulation results. This mean-field analysis can be adapted
 for the case of a fast- and slow-switching $K$:
 \begin{compactitem}
   \item When $\nu\gg 1$, we have  $K(t)\approx {\mathcal K}$ given by Eq.~\eqref{eq:Klim}. 
   Solving  ${\mathcal K}=\bar{K}_c(R_{c})$
   for $\delta$ yields $\delta^*_{{\mathcal K}}=[K_+ + K_- -(2K_+K_-/\bar{K}_c(R_{c}))]/(K_+-K_-)$. The mean-field analysis thus  predicts $P_{\text{ext}}\to 1$ when $\delta<\delta^*_{{\mathcal K}}$, 
  $P_{\text{ext}}\to 0$ if  $\delta>\delta^*_{{\mathcal K}}$, and a sharp extinction-to-survival transition around $\delta=\delta^*_{{\mathcal K}}$. For the example of  Fig.~\ref{fig:Pext_vs_R_chem}(b) with $\nu =100$,
   $\delta^*_{{\mathcal K}}\approx 0.36$, in agreement
  with the simulation results of Fig.~ \ref{fig:Pext_vs_R_chem}(b) where $P_{\text{ext}}(\delta)$ has a sigmoid-shaped profile with a broad crossover
   around $\delta\approx 0.34-0.38$.
  \item When $\nu\ll 1/\langle K \rangle$, we have $K\approx K_{\pm}$ with probability $\frac{1\pm \delta}{2}$ during Phase I. We thus distinguish three cases: (i) If $K_+<\bar{K}_c$, we always  expect extinction, i.e. $P_{\text{ext}}(\delta)\to 1$. (ii)  If $K_-<\bar{K}_c<K_+$, we expect extinction when $K=K_-$ and survival
  if $K=K_+$, yielding  $P_{\text{ext}}(\delta)\approx \frac{1-\delta}{2}$.  (iii)  If $K_->\bar{K}_c$, we always expect  survival and thus $P_{\text{ext}}(\delta)\to 0$. In the example of  Fig.~
 \ref{fig:Pext_vs_R_chem}(b) with $\nu =10^{-4}$, we have  $K_-<\bar{K}_c\approx123.3<K_+$ and obtain the predicted linear relation
  $P_{\text{ext}}(\delta)\approx \frac{1-\delta}{2}$.

  \end{compactitem}
 Neither the mean-field analysis nor the first-step recursion approach can predict how $P_{\text{ext}}$ decreases with $\delta$ when $K$ varies under intermediate switching. In the example of Fig.~\ref{fig:Pext_vs_R_chem}(b) with $\nu=0.1$, $P_{\text{ext}}(\delta)$ is found to decrease almost linearly, which is very similar to the results of the slow switching rate, for these parameter values.

\begin{figure}[t]
    \centering
    \begin{subfigure}[t]{0.32\linewidth}
        \raggedright
        \textnormal{(\textit{a})}
        \par\vspace{1mm}
        \centering
        \includegraphics[width=\linewidth]{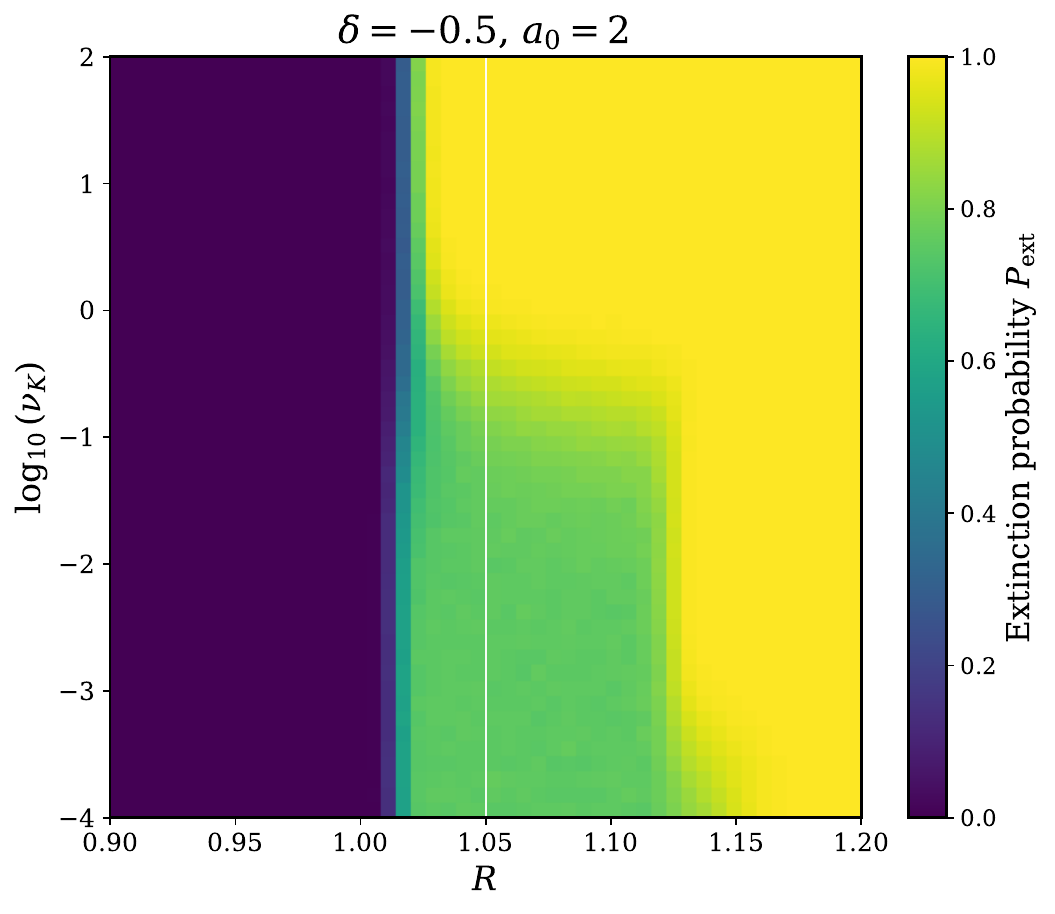}
        \label{fig:chemostat_heatmap_1}
    \end{subfigure}
    \begin{subfigure}[t]{0.32\linewidth}
        \raggedright
        \textnormal{(\textit{b})}
         \par\vspace{1mm}
        \centering
        \includegraphics[width=\linewidth]{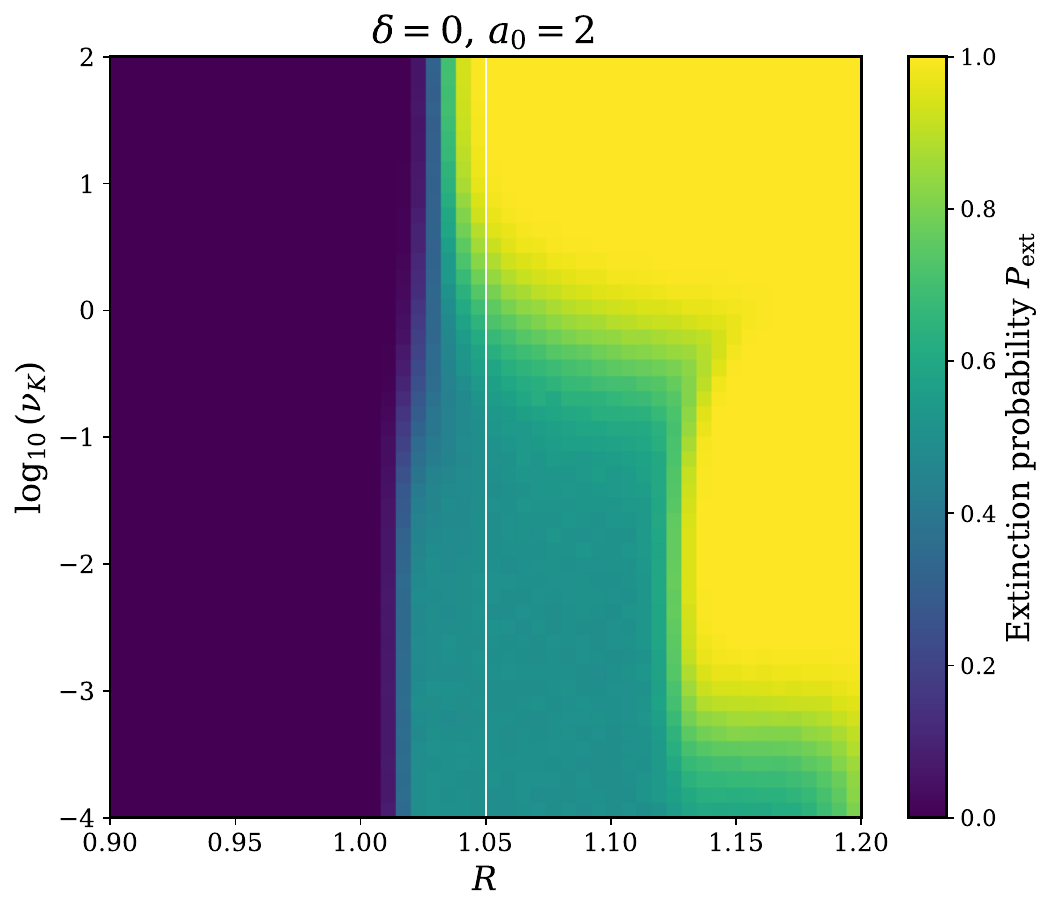}
        \label{fig:chemostat_heatmap_m1}
    \end{subfigure}
    \hfill
    \begin{subfigure}[t]{0.32\linewidth}
        \raggedright
        \textnormal{(\textit{c})}
        \par\vspace{1mm}
        \centering
        \includegraphics[width=\linewidth]{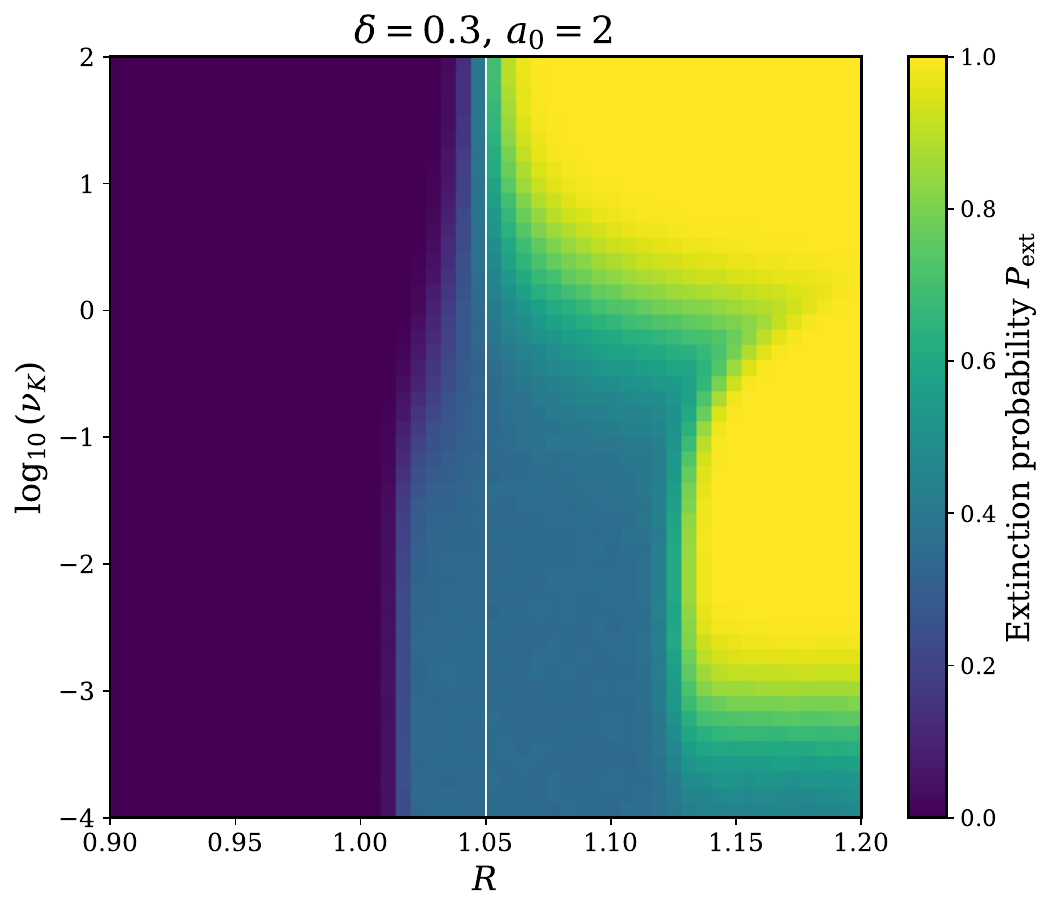}
        \label{fig:chemostat_heatmap_m05}
    \end{subfigure}
    \caption{
 $(R,\nu)$-extinction-heatmaps in the chemostat model
    with  time-switching $K(t)$ after $t=t_M$
    as a function of $R=b_{\rm in}/b_{\rm out}$ and $\nu$
    for different $\delta$ values. $K(t)$ is defined by Eq.~\eqref{eq:K(t)} and $P_{\text{ext}}$ has been obtained from stochastic simulations (see Sec.~C of \cite{SM2026}). The values of  $P_{\text{ext}}$ are colour-coded according to the yellow-blue vertical bar. 
    (a) $\delta=-0.5$,
    (b) $\delta=0$,
    (c) $\delta=0.3$. Other parameters are: $\alpha=1.4\cdot 10^{-3}$, $a_{\text{th}}=1$,  $a_{0}=2$,
     $K_- = 50$, $K_+ = 400$,  $b_{\rm out}=0.4$, and $t_M=2500$. See Fig.~S11 in  \cite{SM2026} for similar heatmaps after $t=t'_M=10t_M$.
    }
    \label{fig:Figheatmaps_chem}
\end{figure}

Fig.~\ref{fig:Figheatmaps_chem} illustrates the joint effect of EV, DFs and $R$ on $P_{\rm ext}$ obtained for $t=t_M=2500$, for $\delta\in \{-0.5,0, 0.3\}$. Population survival occurs for values of $R$ well below $a_{\text{th}}$, while there is extinction for all $(\nu,\delta)$ when $R$ is well above $a_{\text{th}}$. Crossovers and the survival-to-extinction transition arises in the green-cyan regions whose shape and width  depend on $(\nu,\delta)$. In crossover regions, where $R\gtrsim a_{\text{th}}$, neither extinction nor survival are certain.
A vertical cut through $R=1.05$ in Fig.~\ref{fig:Figheatmaps_chem} gives an additional perspective on
  Fig.~\ref{fig:Pext_vs_R_chem}(b): It appears that extinction is not certain ($0<P_{\text{ext}}<1$) when $\nu\lesssim 0.1$, while it is almost certain ($P_{\text{ext}}\approx 1$) when $\nu> 1$ and $\delta\leq 0$.
   This corroborates the results found in  Fig.~\ref{fig:Pext_vs_R_chem}(b) where $P_{\text{ext}}(\delta)$ varies almost linearly with $\delta$ when $\nu=10^{-4}$ and $\nu=0.1$, while $P_{\text{ext}}\approx 1$ when $\delta=0$ and $\nu\gg 1$.
The phenomenon of threshold re-crossing occurring for $\nu\lesssim 1$ and $R\gtrsim a_{\text{th}}$
changes some aspects of these heatmaps in the long run: for $t\gg t_M$, the green-cyan cloud at $\nu\approx 10^{-4}-10^{-3}$ and $R\approx 1.10-1.20$ in Fig.~\ref{fig:Figheatmaps_chem}(c)-(e), becomes yellow as threshold re-crossing and population return to Phase I
followed by its extinction is more likely; see Fig.~\ref{fig:Pext_vs_R_chem}(b). This is confirmed by the heatmaps of Fig.~S11
in Sec.~H 
of  \cite{SM2026}, obtained for $t=t_M'=10t_M$.

\section{Population recovery  in Phase II}
\label{Sec:PhaseII}

When the microbial population survives Phase I, it enters Phase II ($a<a_{\text{th}}$) after a time $t^*$. In Phase II   growth is restored and the population recovers; see Eq.~\eqref{eq:Transition_rates}. The $N$ dynamics is thus logistic, and at mean-field level (constant $K=\bar{K}\gg 1$), $N$ approaches $\bar{K}$ when $t\gg t^*$; see Secs.~\ref{Sec:MF_without-drug-input} and \ref{Sec:MF_chem}.

In  an initially large-but-finite  population, $a_{\text{th}}$  is crossed for the first time
at a {\it random
 time} $t^*$, and $N=0$ is the absorbing state~\cite{allenIntroductionStochasticProcesses2010b,Ewens}.
The population thus eventually goes extinct after a  time  typically much larger than $t_M'$ and practically unobservable ~\cite{assaf2017,AM10,AM11}. The long-time dynamics in Phase II on the timescale $t\sim t_M'\gg t^*$ is thus characterised by the  quasi-stationary distribution ($N$-QSD) of $N$. 

When  $K=\bar{K}\gg 1$ is constant, after $t\sim t_M'$, the population surviving Phase I  settles in  Phase II where it is  characterised by an $N$-QSD  centred around
$N\approx \bar{K}$, in both cases $b_{\rm in}=b_{\rm out}=0$ and  $b_{\rm in}>0; b_{\rm out}>0$; see Fig.~\ref{fig:Fig1}(d, left).
In the without-drug-input model 
subject to a time-switching carrying capacity,  the threshold $a_{\text{th}}$ cannot be crossed more than once. Once a trajectory $N(t)$ reaches Phase II, it grows logistically and is characterised by a well-defined $N$-QSD~\cite{assaf2017,AM10,AM11}.
In the chemostat model ($b_{\rm in}>0; b_{\rm out}>0$), $a(t)$ can cross $a_{\text{th}}$
more than once. There is a specific regime ($\nu\lesssim 1$ and $R\gtrsim a_{\text{th}}$, with $K_+\gg K_-$ and $K_-\sim N_c$) where  re-crossing into Phase I is likely to be observed on the timescale  $t\sim t_M'$,   causing the late  population extinction; see Figs.~\ref{fig:Pext_vs_R_chem}(a,c,d), S8 and S9  in  \cite{SM2026}. When  threshold re-crossing is rare  (on  timescale $t\sim t_M'$) and can be neglected, the population that has reached Phase II  grows logistically and is characterised by its nontrivial $N$-QSD.

When the carrying capacity is defined by Eq.~\eqref{eq:K(t)}, it drives $N(t)$ and the random switching of $K$ shapes the
 $N$-QSD defined as
$p(N)\equiv\mathbb{P}(N(t)=N)$ for $t^*\ll t\lesssim t_M'$.  Many features of the $N$-QSD are well captured
by the ($N$-PDMP) piecewise-deterministic process for $N$~\cite{davisPiecewiseDeterministicMarkovProcesses1984,Rudnicki2015,Wienand2017,Wienand2018}
that is defined in Sec.~G 
of \cite{SM2026}; see Eq.~(S29).
The marginal stationary probability density of the $N$-PDMP,  denoted $p_{{\rm PDMP}}$, can be computed analytically~\cite{Wienand2017,Wienand2018,west2020,Taitelbaum2020,Shibasaki2021,Taitelbaum2023,Hernandez2023,Asker2023,Hernandez2024,Asker2025,Hernandez2026,Mobilia2026}; see Eq.~(S30). Many properties of the  $N$-QSD are well approximated by $p_{{\rm PDMP}}$, as shown by the histograms of Figs.~S6 and S7 in Sec.~G of \cite{SM2026} (obtained after a time $t^*+2.5\cdot 10^4\sim t_M'$). This characterisation of the Phase II $N$-QSD is valid for both model variants ($b_{\rm in}=b_{\rm out}=0$,  $b_{\rm in}>0; b_{\rm out}>0$) when threshold re-crossing and the return to Phase I from Phase II can be neglected. In the regime where threshold re-crossing cannot be neglected and occurs on a timescale $t\sim t_M'$, the long-time dynamics of the chemostat model is characterised by late (but observable) population extinction after its transient sojourn in Phase II; see Fig.~\ref{fig:Pext_vs_R_chem}(c), and the $N$-QSD thus characterises the distribution of the population remaining in Phase II on the timescale $t\sim t_M'$.

\section{Discussion \& Conclusion}
\label{Section:Conclusion}

The spread  of antimicrobial resistance emerges from complex interactions between microbial populations, antibiotics, and fluctuating environmental conditions. These interactions are particularly important when resistance relies on cooperative defence. Bacteria producing drug-degrading enzymes can continuously detoxify the environment, while the drug inhibits microbial growth and reduces the number of cells contributing to detoxification ~\cite{Yurtsev13,vega2014collective,Saebelfeld2022,verdon2024habitat}. This generates a population--environment feedback loop.
Moreover, microbial communities often experience variations in resource availability and population bottlenecks. 
Environmental variability (EV) and demographic fluctuations (DFs)  are therefore often interdependent: environmental changes affect population abundance and hence the strength of demographic noise, while the population modifies its environment through collective drug degradation.

Here, we have investigated this population--environment feedback for a clonal population of $\beta$-lactamase-producing bacteria exposed to a $\beta$-lactam antibiotic in chemostat-inspired settings. We considered two model variants: a chemostat model with continuous drug supply and removal, and a model without drug input or outflow. In both cases, bacteria degrade the antibiotic at a rate proportional to their abundance. Temporal variations in resource availability are represented by a binary-switching carrying capacity that modulates the population death rate.
The resulting dynamics couple three processes: bacterial abundance controls drug degradation, antibiotic concentration determines bacterial growth, and resource availability modulates the population decline. Both model variants initially exhibit a race between population extinction and drug inactivation (Phase I).
If the population detoxifies the environment before becoming extinct, growth is restored and the population can recover (Phase II).
By combining analytical methods with extensive stochastic simulations, we have characterised the extinction probability and conditional mean extinction time. 
In particular, we have analysed how the extinction--survival transition depends on the initial drug concentration and inoculum size, the drug supply-to-removal ratio, and the rate of environmental switching. Our central result is that environmental switching can strongly impair collective drug degradation and substantially enhance the extinction probability. 
In the chemostat model, a particularly interesting regime arises under slow and intermediate switching  for an identified  range of drug supply-to-removal ratios. In this regime, the population may initially inactivate the drug and enter Phase II, but  subsequent switches to resource-poor conditions can reduce its abundance 
for the drug concentration to re-cross the inactivation threshold leading the population back in Phase I. This return to  growth-inhibition eventually leads to late population extinction, producing a contribution to the extinction probability that is missed by an analysis restricted to the first threshold crossing. These results are a striking illustration of how
EV and DFs can jointly undermine cooperative resistance.

The ability of $\beta$-lactamase producers to survive does not depend only on whether drug degradation is possible under fixed conditions, but also on whether 
sufficiently many of them persist to detoxify the environment and maintain the drug concentration below the inhibitory threshold.
EV can hinder this cooperative protection by creating demographic bottlenecks. Conversely, larger inocula and sustained resource-rich conditions strengthen collective defence. Our results therefore connect the inoculum effect and collective resistance to EV and DFs, completing earlier work on cooperative resistance in fluctuating and spatially fragmented populations~\cite{Hernandez2023,Hernandez2024,Hernandez2026,verdon2024habitat,geyrhofer2023}.  
Importantly, the fluctuation-driven late-extinction regime following threshold re-crossing shows that recovery can be transient and does not always imply lasting 
survival.

The drug inactivation threshold $a_{\mathrm{th}}$ represents   the single-cell minimum inhibitory concentration (scMIC), rather than the inoculum-dependent population MIC~\cite{geyrhofer2023,verdon2024habitat}. Thus, survival at $a_0>a_{\mathrm{th}}$, or when the long-term  average drug concentration  exceeds $a_{\mathrm{th}}$, is consistent with the inoculum effect: collective drug degradation allows a population of initial size $N_0$ to survive 
above the scMIC~\cite{Artemova2015}. For computational tractability, we have simulated  populations with carrying capacities of order $10^2$, for which the extinction--survival crossovers remain close to $a_{\mathrm{th}}$. Larger populations sustain  detoxification at higher drug concentrations, shifting the crossovers further above the scMIC. 
Note that microfluidic and single-cell techniques allow to perform experiments with small populations of $10^2$ cells~\cite{keymerBacterialMetapopulationsNanofabricated2006,hsuMicrobialInteractionNetwork2019,totlani2020scalable}.

Our conclusions should, of course, be interpreted in light of the model assumptions. The binary carrying capacity provides a simple representation of abrupt environmental switches. This commonly used description approximates experimental conditions and can be generalised to account for more gradual or periodic environmental variability~\cite{Taitelbaum2020,Taitelbaum2023,Mobilia2026}.
We have used a linear degradation term, but have verified that, for biologically realistic parameters, this approximation yields results similar to those obtained with nonlinear Michaelis--Menten kinetics.
The drug-degradation process is not restricted to a particular mechanism, as it provides a coarse-grained description of both cell-associated and extracellular degradation. This is  relevant because $\beta$-lactams can be degraded by enzymes in the periplasm or  in the extracellular environment ~\cite{Gross2026,Wang2025}. We have  assumed that active enzymes are approximately proportional to the  bacterial abundance. If extracellular enzymes accumulate or persists independently of the population, the modelling of the drug degradation should be modified.

Natural generalisations of this study include competing producer and non-producer populations.
Spatial structure is another important direction, including metapopulations and fragmented habitats ~\cite{Asker2025,Hernandez2026,verdon2024habitat}. In serial-dilution models inspired by batch-culture experiments,  the mechanisms identified here would be studied under  cycles of growth, dilution, and migration~\cite{Abbara2023}. These extensions would help establish how EV, spatial organisation, and community composition can jointly promote or undermine cooperative antimicrobial resistance.

{\flushleft
{\bf Data availability.} The data and codes that support the findings of this study are  available on Fighsare at https://doi.org/10.6084/m9.figshare.35183914~\cite{codes-data-SHNM}.

{\bf Authors’ contributions.}
S.P.S: formal
analysis, investigation, methodology, software, validation, data curation,
visualization, writing—original draft, writing—review and editing;
L.H.-N.: conceptualization, formal
analysis, investigation, methodology, validation,
visualization (supporting), writing—original draft (supporting), writing—review and editing;
M.M.: conceptualization, formal
analysis, funding acquisition, methodology, project administration, supervision, validation, visualization  (supporting),
writing—original draft, writing—review and editing.

\section*{Acknowledgments}
The support of a Ph.D. scholarship to S. P. S.  by the Leeds-York-Hull Natural Environment Research  Council (NERC) Doctoral Training Partnership (DTP) Panorama under grant NE/S007458/1  is thankfully acknowledged.
L.H.-N. and M.M. gratefully acknowledge partial support from the U.K. Engineering and Physical Sciences Research Council (EPSRC) under the Grant No. EP/V014439/1 for the project ‘DMS-EPSRC Eco-Evolutionary Dynamics of Fluctuating Populations’ (\href{https://eedfp.com/}{https://eedfp.com/}).  The authors are grateful to A.~M. Rucklidge for useful discussions.  Part of this work
was undertaken on ARC4, part of the High Performance Computing facilities at the University of Leeds, UK.

\bibliography{bibliography}

\begin{thebibliography}{10}

\bibitem{hibbingBacterialCompetitionSurviving2010}
M.~E. Hibbing, C.~Fuqua, M.~R. Parsek, and S.~B. Peterson.
\newblock Bacterial competition: Surviving and thriving in the microbial jungle.
\newblock {\em Nat. Rev. Microbiol.}, 8(1):15--25, 2010.

\bibitem{ISME2016}
S.~Widder and {\it et al.}
\newblock Challenges in microbial ecology: building predictive understanding of community function and dynamics.
\newblock {\em ISME J.}, 10:2557--2568, 2016.

\bibitem{nguyen2021}
J.~Nguyen, J.~Lara-Gutiérrez, and R.~Stocker.
\newblock Environmental fluctuations and their effects on microbial communities, populations and individuals.
\newblock {\em FEMS Microbiol. Rev.}, 45:fuaa068, 2021.

\bibitem{Murugan21}
A.~Murugan, K.~Husain, and M.J. Rust~{\it et al.}
\newblock Roadmap on biology in time varying environments.
\newblock {\em Phys. Biol.}, 18:041502, 2021.

\bibitem{Chesson94}
P.~Chesson.
\newblock Multispecies competition in variable environments.
\newblock {\em Theoretical Population Biology}, 45:227, 1994.

\bibitem{smits2017}
S.~A. Smits and {\it et al.}
\newblock Seasonal cycling in the gut microbiome of the hadza hunter-gatherers of tanzania.
\newblock {\em Science}, 357:802--–805, 2017.

\bibitem{cignarella2018}
F.~Cignarella and {\it et al.}
\newblock Intermittent fasting confers protection in cns autoimmunity by altering the gut microbiota.
\newblock {\em Cell Metab.}, 27:1222--1235, 2018.

\bibitem{Cremer2019}
J.~Cremer, A.~Melbinger, K.~Wienand, T.~Heriquez, H.~Jung, and E.~Frey.
\newblock Cooperation in microbial populations: Theory and experimental model systems.
\newblock {\em J.~Mol.~Biol.}, 431:4599, 2019.

\bibitem{rodriguez-verdugoRateEnvironmentalFluctuations2019}
A.~{Rodr{\'i}guez-Verdugo}, C.~Vulin, and M.~Ackermann.
\newblock The rate of environmental fluctuations shapes ecological dynamics in a two-species microbial system.
\newblock {\em Ecol. Lett.}, 22(5):838--846, 2019.

\bibitem{abdul2021}
F.~Abdul-Rahman, D.~Tranchina, and D.~Gresham.
\newblock Fluctuating environments maintain genetic diversity through neutral fitness effects and balancing selection.
\newblock {\em Mol. Biol. Evol.}, 38(10):4362--4375, 2021.

\bibitem{Ewens}
W.J. Ewens.
\newblock {\em Mathematical Population Genetics}.
\newblock Springer, New York, 2004.

\bibitem{Kimura}
J.~F. Crow and M.~Kimura.
\newblock {\em An Introduction to Population Genetics Theory}.
\newblock Blackburn Press, Caldwell, NJ, USA, 2009.

\bibitem{Review2018}
U.~Dobramysl, M.~Mobilia, M.~Pleimling, and U.~C. T\"auber.
\newblock Stochastic population dynamics in spatially extended predator–prey systems.
\newblock {\em J. Phys. A: Math. Theor.}, 51:063001, 2018.

\bibitem{Mobilia2026}
M.~Mobilia.
\newblock Dynamics of fluctuating populations in multi-state switching environments, 2026.
\newblock URL: \url{https://doi.org/10.64898/2026.08.11.744206}.

\bibitem{Roughgarden}
J.~Roughgarden.
\newblock {\em Theory of Population Genetics and Evolutionary Ecology: An Introduction}.
\newblock Macmillan, New York, USA, 1979.

\bibitem{chuang2009}
J.~S. Chuang, O.~Rivoire, and S.~Leibler.
\newblock Simpson's paradox in a synthetic microbial system.
\newblock {\em Science}, 323:20150171, 2009.

\bibitem{melbinger2010}
A.~Melbinger, J.~Cremer, and E.~Frey.
\newblock Evolutionary game theory in growing populations.
\newblock {\em Phys. Rev. Lett.}, 105(17):178101, 2010.

\bibitem{cremer2011}
J.~Cremer, A.~Melbinger, and E.~Frey.
\newblock Frey, evolutionary and population dynamics: A coupled approach.
\newblock {\em Phys. Rev. E}, 84:051921, 2011.

\bibitem{cremer2012}
J.~Cremer, A.~Melbinger, and E.~Frey.
\newblock Growth dynamics and the evolution of cooperation in microbial populations.
\newblock {\em Scientific Reports}, 2:281, 2012.

\bibitem{sanchez2013}
A.~Sanchez and J.~Gore.
\newblock Feedback between population and evolutionary dynamics determines the fate of social microbial populations.
\newblock {\em PLoS Biol}, 11:e101547, 2013.

\bibitem{Wienand2017}
K.~Wienand, E.~Frey, and M.~Mobilia.
\newblock Evolution of a {{Fluctuating Population}} in a {{Randomly Switching Environment}}.
\newblock {\em Phys. Rev. Lett.}, 119(15):158301, 2017.

\bibitem{Wienand2018}
K.~Wienand, E.~Frey, and M.~Mobilia.
\newblock Eco-evolutionary dynamics of a population with randomly switching carrying capacity.
\newblock {\em J. R. Soc. Interface}, 15(145):20180343, 2018.

\bibitem{west2020}
R.~West and M.~Mobilia.
\newblock Fixation properties of rock-paper-scissors games in fluctuating populations.
\newblock {\em J. Theor. Biol.}, 491:110135, 2020.

\bibitem{Taitelbaum2020}
A.~Taitelbaum, R.~West, M.~Assaf, and M.~Mobilia.
\newblock Population {{Dynamics}} in a {{Changing Environment}}: {{Random}} versus {{Periodic Switching}}.
\newblock {\em Phys. Rev. Letters}, 125(4):048105, 2020.

\bibitem{Shibasaki2021}
S.~Shibasaki, M.~Mobilia, and S.~Mitri.
\newblock Exclusion of the fittest predicts microbial community diversity in fluctuating environments.
\newblock {\em J. R. Soc. Interface}, 18(183):20210613, 2021.

\bibitem{Taitelbaum2023}
A.~Taitelbaum, R.~West, M.~Mobilia, and M.~Assaf.
\newblock Evolutionary dynamics in a varying environment: {{Continuous}} versus discrete noise.
\newblock {\em Phys. Rev. Res.}, 5(2):L022004, 2023.

\bibitem{Hernandez2023}
L.~{Hern{\'a}ndez-Navarro}, M.~Asker, A.~M. Rucklidge, and M.~Mobilia.
\newblock Coupled environmental and demographic fluctuations shape the evolution of cooperative antimicrobial resistance.
\newblock {\em J. R. Soc. Interface}, 20(208):20230393, 2023.

\bibitem{Asker2023}
M.~Asker, L.~{Hern{\'a}ndez-Navarro}, A.~M. Rucklidge, and M.~Mobilia.
\newblock Coexistence of {{Competing Microbial Strains}} under {{Twofold Environmental Variability}} and {{Demographic Fluctuations}}.
\newblock {\em New J. Phys.}, 25(12):123010, 2023.

\bibitem{Hernandez2024}
L.~{Hern{\'a}ndez-Navarro}, M.~Asker, and M.~Mobilia.
\newblock Eco-evolutionary dynamics of cooperative antimicrobial resistance in a population of fluctuating volume and size.
\newblock {\em J. Phys. A: Math. Theor.}, 57(26):265003, 2024.

\bibitem{Asker2025}
M.~Asker, M.~Swailem, U.~C. T\"auber, and M.~Mobilia.
\newblock Fixation and extinction in time-fluctuating spatially structured metapopulations.
\newblock {\em Phys. Rev. Res.}, 7:043205, 2025.

\bibitem{Hernandez2026}
L.~Hern{\'a}ndez-Navarro, K.~Distefano, U.~C. T\"auber, and Mobilia M.
\newblock Slow spatial migration can help eradicate cooperative antimicrobial resistance in time-varying environments.
\newblock {\em PLoS Comput. Biol.}, 22(3):e1013997, 2026.

\bibitem{Yurtsev13}
E.~A. Yurtsev, H.~X. Chao, M.~S. Datta, T.~Artemova, and J.~Gore.
\newblock Bacterial cheating drives the population dynamics of cooperative antibiotic resistance plasmids.
\newblock {\em Mol. Syst. Biol.}, 9:683, 2013.

\bibitem{Wood2020}
K.~M. Hallinen, J.~Karslake, and K.~B. Wood.
\newblock Delayed antibiotic exposure induces population collapse in enterococcal communities with drug-resistant subpopulations.
\newblock {\em eLife}, 9:e52813, 2020.

\bibitem{coatesAntibioticinducedPopulationFluctuations2018}
J.~Coates, B.~R. Park, D.~Le, E.~{\c S}im{\c s}ek, W.~Chaudhry, and M.~Kim.
\newblock Antibiotic-induced population fluctuations and stochastic clearance of bacteria.
\newblock {\em eLife}, 7:e32976, 2018.

\bibitem{mahrt2021bottleneck}
N.~Mahrt, A.~Tietze, S.~K{\"u}nzel, S.~Franzenburg, C.~Barbosa, G.~Jansen, and H.~Schulenburg.
\newblock Bottleneck size and selection level reproducibly impact evolution of antibiotic resistance.
\newblock {\em Nat. Ecol. Evol.}, 5(9):1233--1242, 2021.

\bibitem{bottery2021ecology}
M.~J. Bottery, J.~W. Pitchford, and V.~P. Friman.
\newblock Ecology and evolution of antimicrobial resistance in bacterial communities.
\newblock {\em ISME J.}, 15(4):939--948, 2021.

\bibitem{raatzPromotingExtinctionMinimizing2023}
M.~Raatz and A.~Traulsen.
\newblock Promoting extinction or minimizing growth? {{The}} impact of treatment on trait trajectories in evolving populations.
\newblock {\em Evolution}, 77(6):1408--1421, 2023.

\bibitem{fruetSpatialStructureFacilitates2024a}
C.~Fruet, E.~L. M{\"u}ller, C.~Loverdo, and A.-F. Bitbol.
\newblock Spatial structure facilitates evolutionary rescue by drug resistance.
\newblock {\em PLoS Comput Biol}, 21(4):e1012861, 2025.

\bibitem{Wahl02}
L.~M. Wahl, P.~J. Gerrish, and I.~Saika-Voivod.
\newblock Evaluating the impact of population bottlenecks in experimental evolution.
\newblock {\em Genetics}, 162:961, 2002.

\bibitem{patwaAdaptationRatesLytic2010}
Z.~Patwa and L.~M. Wahl.
\newblock Adaptation {{Rates}} of {{Lytic Viruses Depend Critically}} on {{Whether Host Cells Survive}} the {{Bottleneck}}.
\newblock {\em Evolution}, 64(4):1166--1172, 2010.

\bibitem{Brockhurst2007b}
M.~A. Brockhurst.
\newblock Population bottlenecks promote cooperation in bacterial biofilms.
\newblock {\em PLoS One}, 2:e634, 2007.

\bibitem{oneill2016tackling}
J~O'Neill.
\newblock Tackling drug-resistant infections globally: final report and recommendations.
\newblock {\em Report}, 2016.

\bibitem{naghavi2024global}
M.~Naghavi, S.~E. Vollset, K.~S. Ikuta, L.~R. Swetschinski, A.~P. Gray, E.~E. Wool, G.~R. Aguilar, T.~Mestrovic, G.~Smith, C.~Han, et~al.
\newblock Global burden of bacterial antimicrobial resistance 1990--2021: a systematic analysis with forecasts to 2050.
\newblock {\em Lancet}, 404(10459):1199--1226, 2024.

\bibitem{livermore95}
D~M Livermore.
\newblock beta-lactamases in laboratory and clinical resistance.
\newblock {\em Clin. Microbiol. Rev.}, 8(4):557, 1995.

\bibitem{bush2016beta}
K.~Bush and P.~A. Bradford.
\newblock $\beta$-lactams and $\beta$-lactamase inhibitors: an overview.
\newblock {\em Cold Spring Harb. Perspect. Med.}, 6(8):a025247, 2016.

\bibitem{betalactam2019}
C.~L. Tooke, P.~Hinchliffe, E.~C. Bragginton, C.~K. Colenso, V.~H.~A. Hirvonen, Y.~Takebayashi, and J.~Spencer.
\newblock $\beta$-lactamases and $\beta$-lactamase inhibitors in the 21st century.
\newblock {\em J.~Mol.~Biol.}, 431(18):3472, 2019.

\bibitem{vega2014collective}
N.~M. Vega and J.~Gore.
\newblock Collective antibiotic resistance: mechanisms and implications.
\newblock {\em Curr. Opin. Microbiol.}, 21:28--34, 2014.

\bibitem{Saebelfeld2022}
M.~Saebelfeld, S.~G. Das, A.~Hagenbeek, J.~Krug, and J.~A.~G.~M. de~Visser.
\newblock Stochastic establishment of {$\beta$}-lactam-resistant {Escherichia coli} mutants reveals conditions for collective resistance.
\newblock {\em Proc. R. Soc. B: Biol. Sci.}, 289(1974):20212486, 2022.

\bibitem{verdon2024habitat}
N.~Verdon, O.~Popescu, S.~Titmuss, and R.~J. Allen.
\newblock Habitat fragmentation enhances microbial collective defence.
\newblock {\em J. R. Soc. Interface}, 22:20240611, 2025.

\bibitem{lindsay2024}
R.~J. Lindsay, P.~J. Holder, M.~Hewlett, and I.~Gudelj.
\newblock Experimental evolution of yeast shows that public-goods upregulation can evolve despite challenges from exploitative non-producers.
\newblock {\em Nat. Commun.}, 15:7810, 2024.

\bibitem{mizrahi2022}
S.~P. Mizrahi, A.~Goyal, and J.~Gore.
\newblock Community interactions drive the evolution of antibiotic tolerance in bacteria.
\newblock {\em Proc. Natl. Acad. Sci. U. S. A.}, 120(3):e2209043119, 2023.

\bibitem{sichert2021}
A.~Sichert and O.~X. Cordero.
\newblock Polysaccharide-bacteria interactions from the lens of evolutionary ecology.
\newblock {\em Front. Microbiol.}, 12:705082,1--10, 2021.

\bibitem{meredith2015}
H.~R. Meredith, J.~K. Srimani, A.~J. Lee, A.~J. Lopatkin, and L.~You.
\newblock Collective antibiotic tolerance: mechanisms, dynamics and intervention.
\newblock {\em Nat. Chem. Biol.}, 11:182, 2015.

\bibitem{bottery2016selective}
M.~J. Bottery, A.~J. Wood, and M.~A. Brockhurst.
\newblock Selective conditions for a multidrug resistance plasmid depend on the sociality of antibiotic resistance.
\newblock {\em Antimicrob. Agents Chemother.}, 60(4):2524--2527, 2016.

\bibitem{Chemostat-book}
H.~L. Smith and P.~E. Waltman.
\newblock {\em The theory of the chemostat: dynamics of microbial competition}.
\newblock Cambridge University Press, 1995.

\bibitem{Yoshida2003}
T.~Yoshida, L.~Jones, S.~Ellner, and et~al.
\newblock Rapid evolution drives ecological dynamics in a predator–prey system.
\newblock {\em Nature}, 424:303--306, 2003.

\bibitem{Lambert2014}
G.~Lambert and E.~Kussell.
\newblock Memory and fintess optimization of bacteria under fluctuating environments.
\newblock {\em PLoS Genet.}, 10(9):e1004556, 2014.

\bibitem{Li2022}
S.~Li, N.~Abdulkadir, F.~Schattenberg, U.~Nunes~da Rocha, V.~Grimm, S.~M\"uller, and Z.~Liu.
\newblock Stabilizing microbial communities by looped mass transfer.
\newblock {\em Proc. Natl. Acad. Sci. U.S.A.}, 119:e2117814119, 2022.

\bibitem{Artemova2015}
T.~Artemova, Y.~Gerardin, C.~Dudley, N.~M. Vega, and J.~Gore.
\newblock Isolated cell behavior drives the evolution of antibiotic resistance.
\newblock {\em Mol Syst Biol}, 11(822):1--11, 2015.

\bibitem{geyrhofer2023}
L.~Geyrhofer, P.~Ruelens, A.~D. Farr, D.~Pesce, J.~A.~G.~M. de~Visser, and N~Brenner.
\newblock Minimal surviving inoculum in collective antibiotic resistance.
\newblock {\em mBio}, 14(2):e02456--22, 2023.

\bibitem{SM2026}
S.~P. Singh, L.~Hern\`andez-Navarro, and M.~Mobilia.
\newblock Supplemental material to ``environmental fluctuations can undermine microbial cooperative resistance in chemostat models''.
\newblock {\em Supplementary Material for this manuscript is available as an ancillary PDF file to this arXiv submission}, 2026.
\newblock In the main text, Eq.~($\mathrm{S}n$) and Fig.~$\mathrm{S}n$ refer respectively to Equation and Figure $n$ of the SM.

\bibitem{andersson2011}
D.~I. Andersson and D.~Hughes.
\newblock Persistence of antibiotic resistance in bacterial populations.
\newblock {\em FEMS Microbiol. Rev.}, 35(5):901, 2011.

\bibitem{allenIntroductionStochasticProcesses2010b}
L.~J.~S. Allen.
\newblock {\em An {{Introduction}} to {{Stochastic Processes}} with {{Applications}} to {{Biology}}}.
\newblock {Pearson Education}, 1 edition, April 2003.

\bibitem{davisPiecewiseDeterministicMarkovProcesses1984}
M.~H.~A. Davis.
\newblock Piecewise-{{Deterministic Markov Processes}}: {{A General Class}} of {{Non-Diffusion Stochastic Models}}.
\newblock {\em Journal of the Royal Statistical Society. Series B (Methodological)}, 46(3):353--388, 1984.

\bibitem{Rudnicki2015}
R.~Rudnicki and M.~Tyran-Kami{\'n}ska.
\newblock Piecewise deterministic markov processes in biological models.
\newblock In Jacek Banasiak, Adam Bobrowski, and Miros{\l}aw Lachowicz, editors, {\em Semigroups of Operators -- Theory and Applications}, volume 113 of {\em Springer Proceedings in Mathematics \& Statistics}, pages 235--255. Springer International Publishing, 2015.

\bibitem{Smith2015}
T.~M. Smith and R.~L. Smith.
\newblock {\em Elements of Ecology}.
\newblock Pearson, 2015.

\bibitem{wittingMicrofluidicSystemCultivation2024}
L.~Witting, J.~Seiffarth, B.~Stute, T.~Schulze, J.~M. Hofer, K.~N{\"o}h, M.~Eisenhut, A.~P.~M. Weber, E.~von Lieres, and D.~Kohlheyer.
\newblock A microfluidic system for the cultivation of cyanobacteria with precise light intensity and {{CO2}} control: Enabling growth data acquisition at single-cell resolution.
\newblock {\em Lab on a Chip}, 2024.

\bibitem{hengge-aronis_survival_1993}
R.~{Hengge-Aronis}.
\newblock Survival of hunger and stress: {{The}} role of {{rpoS}} in early stationary phase gene regulation in {{E}}. coli.
\newblock {\em Cell}, 72(2):165--168, 1993.

\bibitem{morleyEffectsFreezethawStress1983}
C.~R. Morley, J.~A. Trofymow, D.~C. Coleman, and C.~Cambardella.
\newblock Effects of freeze-thaw stress on bacterial populations in soil microcosms.
\newblock {\em Microb. Ecol.}, 9(4):329--340, 1983.

\bibitem{vasi_long-term_1994}
F.~Vasi, M.~Travisano, and R.~E. Lenski.
\newblock Long-{Term} {Experimental} {Evolution} in {Escherichia} coli. {II}. {Changes} in {Life}-{History} {Traits} {During} {Adaptation} to a {Seasonal} {Environment}.
\newblock {\em Am. Nat.}, 144(3):432--456, 1994.

\bibitem{wahlEvaluatingImpactPopulation2002}
L.~M Wahl, P.~J. Gerrish, and I.~{Saika-Voivod}.
\newblock Evaluating the {{Impact}} of {{Population Bottlenecks}} in {{Experimental Evolution}}.
\newblock {\em Genetics}, 162(2):961--971, 2002.

\bibitem{fux_survival_2005}
C.~A. Fux, J.~W. Costerton, P.~S. Stewart, and P.~Stoodley.
\newblock Survival strategies of infectious biofilms.
\newblock {\em Trends Microbiol.}, 13(1):34--40, 2005.

\bibitem{Brockhurst2007a}
M.~A. Brockhurst, A.~Buckling, and A.~Gardner.
\newblock Cooperation peaks at intermediate disturbance.
\newblock {\em Curr. Biol.}, 17:761, 2007.

\bibitem{acar_stochastic_2008}
M.~Acar, J.~T Mettetal, and A.~van Oudenaarden.
\newblock Stochastic switching as a survival strategy in fluctuating environments.
\newblock {\em Nat. Genet.}, 40(4):471--475, 2008.

\bibitem{proft2009microbial}
T.~Proft.
\newblock {\em Microbial Toxins: Current Research and Future Trends}.
\newblock Caister Academic Press, 2009.

\bibitem{caporaso_moving_2011}
J.~G. Caporaso, C.~L. Lauber, E.~K. Costello, D.~Berg-Lyons, A.~Gonzalez, J.~Stombaugh, D.~Knights, P.~Gajer, J.~Ravel, N.~Fierer, J.~I. Gordon, and R.~Knight.
\newblock Moving pictures of the human microbiome.
\newblock {\em Genome Biol.}, 12:R50, 2011.

\bibitem{himeoka_dynamics_2020}
Y.~Himeoka and N.~Mitarai.
\newblock Dynamics of bacterial populations under the feast-famine cycles.
\newblock {\em Phys. Rev. Res.}, 2:013372, 2020.

\bibitem{Tu20}
P.~Tu, L.~Chi, W.~Bodnar, Z.~Zhang, B.~Gao, X.~Bian, J.~Stewart, R.~Fry, and K.~Lu.
\newblock Gut microbiome toxicity: Connecting the environment and gut microbiome-associated diseases.
\newblock {\em Toxics}, 8:19, 2020.

\bibitem{thattai2004}
M.~Thattai and A.~van Oudenaarden.
\newblock Stochastic gene expression in fluctuating environments.
\newblock {\em Genetics}, 167(1):523, 2004.

\bibitem{kussell2005}
E.~Kussell, R.~Kishony, N.~Q. Balaban, and S.~Leibler.
\newblock Bacterial persistence: A model of survival in changing environments.
\newblock {\em Genetics}, 169(4):1807, 2005.

\bibitem{Bena2006}
I.~Bena.
\newblock Dichotomous {{Markov Noise}}: Exact results for out-of-equilibrium systems.
\newblock {\em International Journal of Modern Physics B}, 20:2825, 2006.

\bibitem{HL06}
W.~Horsthemke and R.~Lefever.
\newblock {\em Noise-Induced Transitions}.
\newblock Springer, Berlin, 2006.

\bibitem{Ridolfi11}
L.~Ridolfi, P.~D'Odorico, and F.~Laio.
\newblock {\em Noise-Induced Phenomena in the Envionmental Sciences}.
\newblock Cambridge University Press, Cambridge, U.K., 2011.

\bibitem{assaf2017}
M~Assaf and B~Meerson.
\newblock Wkb theory of large deviations in stochastic populations.
\newblock {\em J. Phys. A: Math. Theor.}, 50:263001, 2017.

\bibitem{AM10}
M.~Assaf and M.~Mobilia.
\newblock Large fluctuations and fixation in evolutionary games.
\newblock {\em J. Stat. Mech.}, P09009, 2010.

\bibitem{AM11}
M.~Assaf and M.~Mobilia.
\newblock Fixation of a deleterious allele under mutation pressure and finite selection intensity.
\newblock {\em J. Theor. Biol.}, 275:93, 2011.

\bibitem{keymerBacterialMetapopulationsNanofabricated2006}
J.~E. Keymer, P.~Galajda, C.~Muldoon, S.~Park, and R.~H. Austin.
\newblock Bacterial metapopulations in nanofabricated landscapes.
\newblock {\em Proc. Natl. Acad. Sci. U. S. A.}, 103(46):17290--17295, 2006.

\bibitem{hsuMicrobialInteractionNetwork2019}
R.~H. Hsu, R.~L. Clark, J.~W. Tan, J.~C. Ahn, S.~Gupta, P.~A. Romero, and O.~S. Venturelli.
\newblock Microbial {{Interaction Network Inference}} in {{Microfluidic Droplets}}.
\newblock {\em Cell Systems}, 9(3):229--242.e4, 2019.

\bibitem{totlani2020scalable}
K.~Totlani, J.-W. Hurkmans, W.~M. van Gulik, M.~T. Kreutzer, and V.~van Steijn.
\newblock Scalable microfluidic droplet on-demand generator for non-steady operation of droplet-based assays.
\newblock {\em Lab Chip}, 20(8):1398--1409, 2020.

\bibitem{Gross2026}
R.~Gross, M.~Mungan, S.~G. Das, M.~Y{\"u}ksel, B.~Maier, T.~Bollenbach, J.~G.~M. de~Visser, and J.~Krug.
\newblock Contributions of intra- and extracellular antibiotic degradation to collective {$\beta$}-lactam survival.
\newblock {\em Proc. Natl. Acad. Sci. U. S. A.}, 123(29):e2526410123, 2026.

\bibitem{Wang2025}
Q.~Wang, S.~Wei, and J.~S. Madsen.
\newblock Cooperative resistance varies among {$\beta$}-lactamases in {Escherichia} coli, with some enabling cross-protection and sustained extracellular activity.
\newblock {\em Commun. Biol.}, 8:968, 2025.

\bibitem{Abbara2023}
A.~Abbara and A.-F. Bitbol.
\newblock Frequent asymmetric migrations suppress natural selection in spatially structured populations.
\newblock {\em PNAS Nexus}, 2(11):pgad392, 2023.

\bibitem{codes-data-SHNM}
S.~P. Singh, L.~Hern\'andez-Navarro, and M.~Mobilia.
\newblock Supporting data and codes.
\newblock {\em Figshare}, 2026.
\newblock URL: \url{https://doi.org/10.6084/m9.figshare.35183914}.

\end{thebibliography}

\end{document}